\documentclass[12pt]{article}

\usepackage[T1]{fontenc}
\usepackage{lmodern}
\usepackage[margin=1in]{geometry}
\usepackage{graphicx}
\usepackage{subcaption}
\usepackage{caption}
\usepackage{setspace}
\usepackage{booktabs}
\usepackage{multirow}
\usepackage{array}
\usepackage{amsmath}
\usepackage{longtable}
\usepackage{float}
\usepackage{placeins}
\PassOptionsToPackage{hyphens}{url}
\usepackage[hidelinks]{hyperref}
\usepackage[multiple]{footmisc}

\usepackage{natbib}
\setcitestyle{authoryear,round}

\title{Political Cycles in AI Safety Research}
\author{Philine Widmer \and Oliver Vanden Eynde \and Dominic Rohner%
\thanks{\scriptsize Widmer: UniDistance Suisse and Paris School of Economics (email: \url{philine.widmer@gmail.com}); Vanden Eynde: Paris School of Economics, CNRS, and CEPR (email: \url{o.vandeneynde@psemail.eu}); Rohner: University of Lausanne, CEPR (email: \url{dominic.rohner@unil.ch}). We thank Fr\'ed\'eric Becerril, Alberto Ornaghi, and Tahere Talaei for excellent research assistance. This research received no external funding. Disclosure: In 2021, Widmer received a grant from Open Philanthropy (now Coefficient Giving) for a three-month research project on political risks from advances in artificial intelligence, and in 2023 she was an Oxford Global Priorities Fellow at the Global Priorities Institute, University of Oxford. Neither supported the research in this paper. The authors have no other relevant or material financial interests that relate to the research described in this paper.}}
\date{January 2027}

\begin{document}
\maketitle

\begin{abstract}\noindent
Artificial intelligence (AI) safety is a global public good that the market may underprovide. Public funding could help fill this gap, but exposes safety research to political cycles. In January 2025, the U.S.\ administration revoked the federal AI safety framework and made AI dominance its stated goal. Assembling a novel dataset of 371,877 AI research preprints, we find that from 2025 on, the share of safety research fell at more NSF-exposed U.S.\ universities relative to less exposed ones, and at U.S.\ universities relative to the U.K.\ and China. The decline extends to papers without federal funding. We examine transmission channels.

\end{abstract}
\newpage

\section{Introduction}\label{sec_intro}

The adoption of artificial intelligence (AI) has been rapid. The share of surveyed organizations reporting AI use rose from 55\% to 78\% between 2023 and 2024 \citep{aiindex2025}, and within two years of the release of ChatGPT, nearly 40\% of Americans aged 18--64 were using generative AI; a diffusion faster than that of the personal computer or the internet at comparable points after launch \citep{bick2024rapid}. Capabilities have advanced quickly as well: on three demanding benchmarks introduced in 2023, scores rose by 19, 49, and 67 percentage points within a year \citep{aiindex2025}.

The financial returns to capability advances accrue largely to the firms that achieve them, yet AI safety risks affect everyone, beyond subscribers and users. Potential safety risks include, among others, accidents and systemic failures, as well as misuses for purposes such as crime and terrorism. Put differently, AI safety is a public good \citep{ho2023international}, and safety gaps resemble a classic negative externality, where some costs fall on third parties. As a result, not all safety costs are adequately priced into AI products. Developers who do not internalize these costs will typically invest too little in safety \citep{acemoglu2024regulating, korinek2024challenges, brynjolfsson2025agenda}. In recent months and weeks, public concerns about safety, labor market outcomes, and negative externalities from data centers have surged \citep{ortutay2026poll}.

Public economic theory suggests that, in the presence of public goods and negative externalities, the state may need to step in to internalize negative or positive externalities through taxes, subsidies, or regulation. This can, e.g., take the form of public support for underprovided research, particularly early in a technology's development \citep{acemoglu2012environment, guerreiro2023regulating, gans2025learning}. In line with this, academia plays a key role in AI safety research. In fact, 80\% of AI safety research papers have a university-affiliated first author, and among U.S.\ safety papers posted before 2025 that acknowledge a federal agency in their full text, 87\% name the National Science Foundation (NSF) or the Department of Defense (DoD).\footnote{These numbers refer to our own corpus on AI research papers, which we describe below.}

While national policy programs may suffice for externalities confined to national borders (say, regulation of local soil pollution), for international global externalities, again, internalization is incomplete. As safety knowledge spills across borders, no single country appropriates the full return to producing it \citep{cihon2020fragmentation, trager2023international}, typically leading to underprovision.

Moreover, the stakes are further raised by intense competition over leadership in a potentially path-breaking technology. In models of AI development races, competing firms or countries may cut safety efforts as competition intensifies, although everyone bears the resulting risk \citep{armstrong2016racing, han2020regulate, cimpeanu2022races}. Thus, when there is a type of ``arms race'' about technological dominance, the contending powers may trade off safety against market power.\footnote{The literature on armed conflict (see, e.g., the handbook chapter of \citealt{rohner2026armed}) studies ``security dilemmas,'' traditionally linked to nuclear arms races \citep{jervis1978cooperation}, and more recently to AI competition \citep{zeng2025chatgpt}.} The choice of how much weight to put on safety versus market dominance may differ across governments, leading potentially to political cycles.

In a nutshell, there may be two distortions. First, the U.S.\ and China may focus their decisions on the security concerns of their populations, which account for only roughly a fifth of the world population, and thus only partially internalize the security needs of the remaining 80\% of humanity. Further, if political cycles lead to movements in AI safety research, this can entail costs, similarly to the effects of traditional political business cycles \citep{nordhaus1975political, drazen2000political}. In particular, these cycles can be ``partisan,'' in the sense that policies change because the parties alternating in office have different objectives \citep{hibbs1977political, alesina1987macroeconomic}.

In the current contribution, we study empirically how political cycles affect AI safety research. In particular, we exploit a natural experiment in the United States. From October 2023, when Executive Order 14110 was issued, the U.S.\ had a federal AI safety framework. The policy changed on January 20, 2025, when the new administration rescinded Executive Order 14110 \citep{eo14148} and, three days later, issued Executive Order 14179 \citep{eo14179}, which stated the goal ``to sustain and enhance America's global AI dominance.'' This change was accompanied by a series of statements by the U.S.\ administration highlighting the importance of ``winning the race.'' In April 2025, the NSF began terminating active awards that ``no longer effectuate the program goals or agency priorities'' \citep{nsf2025priorities}. In June 2025, the Commerce Department renamed its AI Safety Institute the Center for AI Standards and Innovation (CAISI) \citep{commerce2025caisi}. In addition, the administration announced further grant terminations and cuts to research funding. We discuss these policy changes at length below (Section~\ref{sec_background}, Appendix~\ref{app:record}).

For our econometric analysis, we measure how research output on AI evolved around this change, depending on a university's exposure to federal funding. Our sample consists of the universe of 371,877 arXiv preprints on AI, covering January 2021 through July 2026. We study which of these analyze questions related to AI safety. AI safety is a recognized academic field that addresses the problem of building systems that do not behave in unintended and harmful ways \citep{amodei2016concrete}. In the taxonomy of \citet{hendrycks2021unsolved}, it spans robustness to adversarial and distributional failures, monitoring and detection of hazards, aligning model objectives with human intent, and mitigating systemic and deployment risks.\footnote{We use ``AI safety'' as the umbrella term of this literature \citep{amodei2016concrete, hendrycks2021unsolved, nist2023ai1003}. The narrower term \emph{AI alignment}, ensuring that systems pursue the objectives their designers intend \citep{ngo2024alignment, ji2025alignment}, is one subfield of safety in this taxonomy. Our measurement (Section~\ref{sec_data}) operationalizes the umbrella definition of \cite{hendrycks2021unsolved}: a written definition that covers all four areas of the taxonomy is applied to every abstract in the corpus.} Since our corpus consists of AI preprints, our main focus is technical research on AI safety.

To classify papers, we rely on a large language model (LLM) classifier that flags safety content in every abstract, which we validate against two independent human annotators (graduate students in computer science) and two external benchmarks. To link authors to federal exposure, we extract their affiliations from the papers themselves, connect them to canonical institutions, and link them to detailed federal spending data. Exposure is measured ex ante: each institution's NSF and DoD obligations are recorded during the Biden administration, from the second quarter of fiscal year (FY) 2021 through the first quarter of FY2025. So, they are fixed before the change of government.\footnote{In our main analyses, a paper counts as a U.S.\ university paper when both its first author and its last author are at U.S.\ universities, and it takes the smaller of the two institutions' exposures. In AI research, unlike in some other academic disciplines like economics, authors are not listed alphabetically: the first author usually carries out much of the work, and the last author usually leads the group that funds it.} We carry out two comparisons. Within the United States, we compare universities along this continuous funding gradient before 2025 and from 2025 on, holding arXiv category and year fixed. Across countries, we compare U.S.\ and U.K.\ universities. In our data, U.K.\ universities are the largest Western contributors after U.S.\ universities, both for AI papers overall and for safety papers specifically.

\begin{figure}[!htbp]\centering
\includegraphics[width=0.98\textwidth]{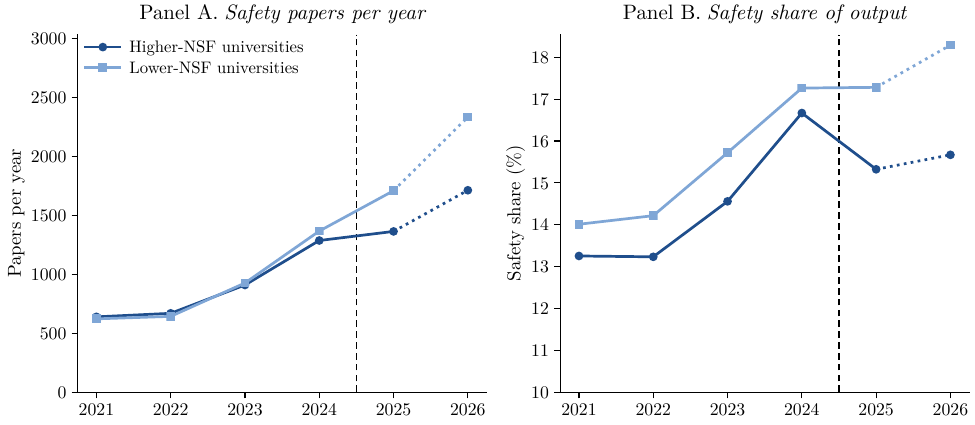}
\caption{Safety research at U.S.\ universities is higher than in any earlier year in both halves of the exposure split; but research at higher-NSF-exposed universities grew less. Panel A: AI-safety papers per year at U.S.\ universities above and below the paper-weighted median of Biden-window NSF obligations (\$245M); a paper counts as a U.S.\ university paper when its first and its last author are at U.S.\ universities, and it takes the smaller of the two institutions' obligations. Panel B: safety share of each half's output; the axis starts at 10\%. Dotted segment: 2026 covers January--July (counts annualized, shares as observed). Dashed line: January 2025.}\label{fig:counts}
\end{figure}

Our first finding is aggregate: the yearly number of safety papers continued to grow in every group we track (Figure~\ref{fig:counts}). Yet, relatively speaking, from 2025 on, the safety share fell by 0.86 percentage points more for papers at the 75th than at the 25th percentile of NSF exposure, which amounts to about 6\% of the pre-period mean of 15.2\%. Further, the U.S.\ safety share fell by 3.0 percentage points relative to the U.K., about a fifth of the pre-period mean. Relative to Chinese universities, whose safety share kept rising, the U.S.\ share fell by 1.3 percentage points, and the gap is larger at the more exposed half of U.S.\ universities. We also show evidence that the concurrent turn of AI research toward reasoning is very unlikely to account for these results. 

The remaining evidence examines mechanisms and transmission channels. First, universities did not react to announcements alone: the October 2023 Biden executive order changed the stated federal stance, but not research funding. We find that this change was not followed by any reallocation of research output. Next, when we drop every paper that acknowledges direct support from a federal science agency, the funding gradients are nearly as large as before, and the decline relative to the U.K.\ remains almost equally large. We conclude that our results do not reflect the mechanical loss of federally funded projects.

In terms of topics, the relative decline is strongest in ``robustness'' and ``systemic safety'' research. The fairness and misinformation topics, closest to those named for removal in 2025 policy documents, drop in the U.S. relative to the U.K., consistent with an overall U.S. response.\footnote{However, these topics do not fall clearly along the within-U.S. funding gradients. Alignment research shows no clear decline. This area is broad: it includes the preference-tuning of deployed models next to foundational alignment problems (a distinction we return to below). The foundational sub-areas, namely reward hacking, scalable oversight, corrigibility, and control, account for only about a tenth of its papers.}

When asking which researchers drive the relative decline, we find that more than half of the raw funding gradient comes from established researchers who changed their own topic mix. For DoD exposure, the remainder is explained by turnover in who publishes at exposed universities. Meanwhile, for NSF exposure, researcher exits and entries offset each other. Finally, we ask where the relative decline is concentrated. The funding gradients appear at universities and not at firms, including corporate AI laboratories. Among universities, the relative decline is largest at public universities in states that voted for the Democratic Party. The safety share also fell more at universities that lost an AI-related NSF award in the terminations of spring 2025.

This paper speaks to several academic disciplines and fields. One particularly relevant body of literature is, of course, AI safety. Concerns that advanced AI could pose serious risks predate the current boom \citep{yudkowsky2008artificial, bostrom2014superintelligence, russell2015research}. Within the technical community, several authors distinguish the preference-tuning of deployed models (which commercial developers supply because it directly relates to how helpful users find the product) from foundational alignment problems such as reward hacking, deception, and scalable oversight \citep{hubinger2019risks, casper2023open, qi2024safety}. In research on language models, the term ``alignment'' has since 2021 also been used for tuning a model to its users' instructions and preferences \citep{askell2021general, ouyang2022training, wang2023aligning} (which is why we use the broader term ``safety'' rather than just ``alignment'').

A separate tradition argues that the central issues are (also) societal: discrimination, misinformation, political bias, accountability for deployed systems, and the concentration of power \citep{bender2021parrots, raji2020closing, barocas2023fairness, gebru2024tescreal,boboshin2025chatbots}.\footnote{We do not adjudicate between these (at times overlapping) conceptions. Our definition spans all of them (Section~\ref{sec_data}), and Section~\ref{sec_kind} reports results for each of the definition's four areas separately.}\footnote{The Emerging Technology Observatory counts AI safety articles by country and organization in a broad bibliometric corpus \citep{eto2026almanac}; we relate such counts to the federal funding of the universities that produce them. The yearly Shallow Review of Technical AI Safety maps the field's research agendas and names their funders \citep{arb2025shallow}.}

Within economics, there are also different relevant strands. First, our present study is related to work on political pressure and the content of science: theoretical models of anticipatory self-censorship \citep{morris2001political, loury1994self, prendergast1993yes, prat2005wrong, gentzkow2006media} and empirical studies of ``chilling effects'' \citep{chang2021political}. \citet{widmer2026econ} document an anticipatory shift in the content of economics papers after the Trump administration flagged words related to gender, race, and the environment in early 2025.

Second, the economics of AI safety literature is relevant for the current study \citep{jones2024dilemma, acemoglu2024regulating, guerreiro2023regulating, gans2025learning, korinek2024challenges}. This work weighs the benefits of AI against its risks. It asks how far and how fast AI should be adopted and how it should be regulated.

Third, there is a relevant literature studying the division of labor between public and private research \citep{liang2024complementary, jurowetzki2021privatization, ahmed2023growing, akcigit2026attention, archibugi2018retreat}. The public-good logic predicts that private laboratories will not offset a public-sector pullback.

Fourth, our study relates to work on how scientists respond to research funding. \citet{myers2020elasticity} shows that it takes substantial funding to change the direction of scientists' research. \citet{popp2026direction} find that a mission-oriented U.S.\ energy research program shifts funded scientists into new topics for years, whereas general funding calls mostly advance research already under way. According to \citet{azoulay2026exodus}, fewer young biomedical scientists say they are likely to stay in academia or in the United States after the changes in U.S.\ science funding policy that began in early 2025.

Our paper adds to these literatures, as it is, to the best of our knowledge, the first to estimate the impact of political cycles on AI safety research. While the issue of AI safety is timely, the analysis also bears broader lessons about the handling of externalities in complex private-public settings. The fast impact of political changes on scientific output contradicts the view that researchers pursue knowledge independently in their ivory towers. As a result, science policy can have real (positive or negative) impacts and affect our collective ability to deal with ``grand challenges.''

The paper proceeds as follows. Section~\ref{sec_background} discusses the policy environment. Section~\ref{sec_data} describes the corpus, the measurement and its validation, and Section~\ref{sec_approach} is devoted to the empirical approach. Next, Section~\ref{sec_results} presents the main results and robustness analyses, and Section~\ref{sec_mech} studies the mechanisms, including which kinds of safety research have declined. Finally, Section~\ref{sec_conclusion} concludes.

\section[Background: Federal AI Policy and Research Funding, 2023--2026]{Background: Federal AI Policy and Research\\ Funding, 2023--2026}\label{sec_background}

This section describes the U.S.\ policy background to our results in Sections~\ref{sec_results} and~\ref{sec_mech}. Appendix~\ref{app:record} provides further sources and dates.

\paragraph{Federal AI policy.}
As AI systems became more capable and more widely used, researchers and policy experts began to call for regulating the most capable models \citep{anderljung2023frontier}. In October 2023, Joe Biden's Executive Order 14110 established a federal safety framework for AI: It directed the Commerce Department to require developers of the largest models to report to the government under the Defense Production Act, and it tasked the National Institute of Standards and Technology (NIST) with developing red-teaming guidance \citep{eo14110}. Two days later, the Commerce Department announced the U.S.\ AI Safety Institute to support its tasks under the order \citep{commerce2023aisi}.

After Donald Trump won the November 2024 presidential election, a series of decisions and statements signaled a shift in priorities. On January 20, 2025, Executive Order 14148 rescinded Biden's order \citep{eo14148}, and three days later Executive Order 14179 declared it a national policy ``to sustain and enhance America's global AI dominance'' \citep{eo14179}. In the same spirit, Vice President J.D. Vance opened his address to the Paris AI Action Summit in February 2025 with ``I'm not here this morning to talk about AI safety'' \citep{vance2025paris}.
In June 2025, the Commerce Department renamed the AI Safety Institute the Center for AI Standards and Innovation (CAISI), i.e., removing ``Safety'' from the name \citep{commerce2025caisi}.\footnote{After the end of our sample, Executive Order 14434 of September 29, 2026, directed federal agencies to use ``Super Intelligence'' in place of ``Artificial Intelligence'' in their communications \citep{eo14434}. NIST now calls the center the Center for Advancing Innovation and Standards for Super Intelligence (CAISSI) \citep{nist2026caissi}. We keep the name CAISI, which was in use in our sample period.} The administration presented CAISI as a standards institute devoted to the measurement science of models \citep{kratsios2025unpacking}; observers read the renaming as a shift in national priorities from long-term risk mitigation and public accountability toward innovation, speed, and global competitiveness \citep{carvao2025safety}.

In July 2025, the administration presented an AI Action Plan of its own, \emph{Winning the Race}, which opens with: ``The United States is in a race to achieve global dominance in artificial intelligence'' \citep{whitehouse2025actionplan}. The plan has three pillars: innovation, infrastructure, and international diplomacy and security. Observers summarized its aims as winning the AI race against China, spurring innovation at home, and promoting U.S.\ technology abroad \citep{winterlevy2025assessing}. While the plan recommends research on the interpretability, control, and robustness of AI systems, it motivates this research by the need for reliable AI in ``defense, national security, or other applications where lives are at stake'' and attaches no funding to it (Appendix~\ref{app:record}). Some observers argued that the plan avoids the word ``safety,'' keeps safety-related work mainly where it concerns national security and misuse, such as evaluating frontier models for chemical, biological, radiological, nuclear, and cyber risks, and generally puts innovation ahead of guardrails \citep{winterlevy2025assessing, friedland2025recap}. Another goal of the plan is explicit: removing what it sees as ideological bias from AI \citep{winterlevy2025assessing, friedland2025recap}. It recommends that the Commerce Department, through NIST, revise the NIST AI Risk Management Framework ``to eliminate references to misinformation, Diversity, Equity, and Inclusion, and climate change'' \citep{whitehouse2025actionplan}. This was in line with other measures of the administration, such as flagging words related to gender, race, and the environment in early 2025, after which economics papers changed their content in anticipation \citep{widmer2026econ}. Finally, and more anecdotally, on September 14, 2026, after the end of our sample period, the U.S.\ president wrote on Truth Social \citep{trump2026truthsocial}: ``The only control or `guardrails' that AI needs is a STRONG AND SMART (High IQ!) PRESIDENT, and the U.S.A. has that, in spades!''

In a nutshell, we do not claim that the current U.S. administration necessarily neglects AI safety. Simply, as discussed above, observers have interpreted the aforementioned measures and announcements \citep[e.g.,][]{winterlevy2025assessing, friedland2025recap} as putting increasing emphasis on innovation and winning the ``race'' against China. In the context of our study, this \textit{perceived} focus on innovation rather than on AI safety may be sufficient to affect research priorities.

\paragraph{Research funding.}
Federal research funding, including support for AI safety research, is a discretionary choice of the administration in office, within limits set by Congress and the courts. In 2025, the administration changed it through four channels, none of them specific to AI. First, award terminations: From April on, the NSF terminated 1,667 active awards with \$1.345 billion in obligations, on the ground that they ``no longer effectuate the program goals or agency priorities''; the agency added that it ``will not support research with the goal of combating `misinformation,' `disinformation,' and `malinformation' that could be used to infringe on the constitutionally protected speech rights of American citizens across the United States in a manner that advances a preferred narrative about significant matters of public debate'' \citep{nsf2025priorities, nsf2025terminatedlist}. Only 118 of these awards (\$61.7 million) were in NSF's computer-science directorate, but the misinformation research the agency flagged includes work on AI-generated misinformation, which our definition counts as safety research (Section~\ref{sec_data}). The National Institutes of Health (NIH), the main federal funder of biomedical research, terminated 2,291 grants (\$2.45 billion rescinded) between February and August \citep{oliveira2026nih}. Second, caps of 15\% on indirect costs, the part of a grant that pays for a university's overhead, were imposed on NIH awards in February and announced for NSF awards in May. Courts blocked the first cap and annulled the second \citep{nihcap2025, nsfcap2025}. Third, the administration froze federal funding to individual universities, among them Columbia, Brown, and Harvard. A court annulled the Harvard freeze in September 2025. Fourth, the FY2026 budget request proposed cutting the NSF by 57\% \citep{crs2026nsf}; in January 2026, Congress rejected this cut and funded the NSF 3.4\% below its FY2025 level \citep{pl11974}. Announced reductions were therefore much larger than realized and sustained reductions. However, the final amounts are hard to judge for now. For example, when FY2026 ended in September 2026, the NSF had \$1.9 billion that it had not yet committed but can still spend, up from \$0.4 billion a year earlier \citep{nsf2026afr}.
Section~\ref{sec_mech} asks whether the decline in AI safety research that we measure is confined to papers that federal agencies paid for, and whether it is associated with the terminations.

\paragraph{Legal basis of the AI Safety Institute.}
The AI Safety Institute was created by the Commerce Department, not by an act of Congress, so the administration in office could rename and refocus it on its own, as it did in June 2025. In 2024, both chambers advanced bills to change that: the Senate Commerce Committee approved S.~4178, and the House Science Committee approved H.R.~9497 \citep{s4178future, hr9497ai}. In October 2024, a coalition of more than sixty firms, industry associations, civil society groups, and universities, including Amazon, Anthropic, Google, Meta, Microsoft, and OpenAI, urged congressional leadership to enact such legislation before the end of the year \citep{iti2024letter}.\footnote{One cannot rule out that the firms' motives may, in part, have been competitive \citep[see][for the general argument]{metcalf2026capture}. For our purposes, these motives do not matter; what matters is that the institute had no law of its own.} Neither bill came to a vote in the full Senate or House, and both lapsed when that Congress ended. The institute therefore entered 2025 without its own law.

\paragraph{Implications for our analysis.}
Three features of this context matter for our analysis. First, recent U.S.\ administrations differ in how they (were perceived to) weigh AI safety against other goals, such as the speed of innovation, competition with China, and the political content of AI systems. Second, federal research funding, on which U.S.\ universities depend, is a discretionary choice of the administration in office, and in 2025 the administration showed that it would use that discretion. Third, no law specifically protects the AI Safety Institute or federal funding for AI safety research from such changes. Together, these features can produce political cycles in AI safety research. For our analysis, the key event is the change of government on January 20, 2025. We work with calendar years and compare research from 2025 and 2026 with research from 2021 to 2024 (Section~\ref{sec_approach}). Our data start in 2021, so that the earlier period matches the four years of the Biden administration.

\section{Data and Measurement}\label{sec_data}

\subsection{Corpus and dates}

Our corpus comprises the universe of AI research preprints on arXiv from January 2021 to July 2026. arXiv is an open-access platform, curated by volunteer moderators, on which researchers post their working papers (preprints); in computer science, it is the main outlet for such papers.

Specifically, we focus on the six core AI categories: artificial intelligence (cs.AI), machine learning (cs.LG), computation and language (cs.CL), cryptography and security (cs.CR), computers and society (cs.CY), and multiagent systems (cs.MA). Posting typically precedes or accompanies peer review, so preprints reveal research choices almost in real time, before peer review filters them. Thus, the corpus is the most important open research record of the field: it measures what researchers chose to work on and to make public. What this record omits is work that firms conduct in-house and do not release, release late, or release only on their own websites. The open record is nonetheless the relevant one for our question, for two reasons. First, the spillovers that motivate public support for safety research arise only from disclosed knowledge: other developers, regulators, and researchers can neither build on nor check work that stays in-house. Second, our main comparisons are between universities, where publication is the norm, so they do not depend on what firms disclose; universities are also the largest aggregate producer of published safety research, and the principal one whose publication decisions are typically not filtered by a commercial interest.

We download each paper's metadata (title, abstract, author list, categories, and posting dates) from the arXiv application programming interface (API), together with its full text as a PDF. We read the authors' affiliations from the first page and build further measures from the full text (Section~\ref{sec_aux}). On arXiv, each paper has one primary category, which its authors choose at submission, and can be cross-listed in further categories. A paper enters our corpus when its primary category or one of its cross-listings is among the six core AI categories, and a paper listed in several of them enters once. Where the analysis needs a single category per paper (the category fixed effects), we use the primary category. We exclude papers whose first page cannot be read; they make up under 1\% of the corpus. This leaves us with a corpus of 371,877 papers.

Since our time window starts in 2021, the entire pre-treatment period falls within a single presidential administration. Going back much further would also add few safety papers: the number of articles on AI safety grew by 460\% between 2019 and 2024 \citep{eto2026almanac}. Some authors in computer science submit their papers to conferences before posting a working paper. In such cases, a paper's content is fixed when it is submitted, not when it appears. Therefore, we date papers that appeared at one of six major computer science conferences by that conference's submission deadline\footnote{We collect these dates from the NeurIPS, ICML, ICLR, AAAI, ACL, and EMNLP websites. NeurIPS: Conference on Neural Information Processing Systems; ICML: International Conference on Machine Learning; ICLR: International Conference on Learning Representations; AAAI: Conference on Artificial Intelligence of the Association for the Advancement of Artificial Intelligence; ACL: Annual Meeting of the Association for Computational Linguistics; EMNLP: Conference on Empirical Methods in Natural Language Processing.}, or by their first arXiv posting when that is earlier. All other papers get the date of their first arXiv posting.\footnote{A conference paper gets its deadline date only once it is linked to its conference, and recent papers are linked less often. With every paper dated by its first arXiv posting instead, the three main estimates are $-0.88$ (NSF), $-0.63$ (DoD), and $-2.90$ (U.S.--U.K.), against $-0.91$, $-0.65$, and $-2.95$, all with $p<0.001$.} We take each paper's venue, that is, the conference or journal that published it, from Semantic Scholar, a bibliographic database that links preprints to their published versions and has a record for 99.7\% of our papers.\footnote{We work with calendar years throughout: the post period comprises 2025 and 2026, so a paper belongs to it when its effective date falls on or after January 1, 2025. The 19 days of January 2025 that precede the change of government thus count toward the post period. Because our data end in July 2026, the 2026 bin of the yearly figures covers January through July and is marked as partial; the half-yearly figures end with the last complete bin (2026H1).}

\subsection{Authors, institutions, and funding exposure}

\paragraph{Affiliations.}
We extract every author's affiliation from the paper's own first page. An open-weight language model (gpt-oss-120b) reads the first-page text together with the author list from the metadata and returns the institution of each author.\footnote{Pages longer than 10,000 characters are skipped. When an author lists several institutions, which happens for 12\% of author-paper pairs, we assign the author to the first one listed. An author whose affiliation is missing on a paper inherits it from the same author's other papers. We observed two common mistakes in assigning authors to institutions: a center or other unit of a university, listed before the university, was taken as the author's institution, and a university was assigned when the page names an organization of its own, such as an affiliated hospital. Hence, Claude Fable 5.2 reviewed the 3,164 cases in which one of these mistakes could occur, leaving aside plainly separate institutions such as companies or universities abroad. Based mostly on institution names, it proposed a set of corrections. These corrections are hard-coded and replicable. Where a second extraction of the same page names a university's campus abroad, that name and its country are kept.} For an author at a university, we ask the model for the university itself rather than a school, laboratory, or center within it; a company's research laboratory, a national laboratory, and a federally funded research center count as institutions of their own.  We then de-duplicate the resulting strings into canonical institutions, so that spellings, abbreviations, departments, and campuses of one institution map to a single entry.

Each affiliation string also receives a country and an organization type (university, industry, research institute, government, or corporate AI laboratory) from the same language model.\footnote{We take the model's answer only where nothing more reliable is available. We consider an institution a university if we can link it to the HERD or HESA list of universities, or if its name includes a word such as ``university'' or ``college''; the model decides the remaining cases. In the United States and the United Kingdom, the link alone decides: an institution is a university only if one of its names is linked to a record of the list and a name of the institution matches the name of that record. For every U.S.\ institution with at least five papers that an earlier annotation had not linked to HERD, we compared the name with the HERD list by hand and added the missing links, and we added in the same way seven links that the final annotation missed (261 names of 143 universities).} We identify corporate AI laboratories from the wording of the affiliation. An affiliation counts as a laboratory when it names one of the laboratories on a list that we compiled (for example, IBM Research, Microsoft Research, Google Research, Meta AI and FAIR, AWS AI Labs, Google DeepMind, OpenAI, and Anthropic), or when the language model recognizes it as an AI laboratory although it is not on the list. For laboratory names that are not on the list, we observed that the type and the country often differ when another language model reads the same pages. Hence, Claude Fable 5.2 reviewed the frequent ones together with the first pages of their papers and proposed a type and a country for each. These corrections are hard-coded and replicable. An affiliation that names only the company counts as ``other industry'': an author who signs as ``Microsoft Research'' or ``Google Research'' is a laboratory author, and one who signs as ``Microsoft'' or ``Google'' is an industry author.
Of the 4,870 U.S.\ papers with a laboratory first and last author (see the roles of these authors in the next paragraph), Google accounts for 26\%, Meta for 19\%, IBM for 13\%, Microsoft for 11\%, Amazon for 9\%, and OpenAI and Anthropic together for 3\%; Google DeepMind's papers are assigned to the U.K., the laboratory's seat, and do not enter the U.S.\ series.\footnote{Google Brain was merged into Google DeepMind in April 2023. The laboratory series of Figure~\ref{fig:sector} is similar without Google, and when the papers signed Google DeepMind are added to it.} A U.S.\ university is an institution on the list of the NSF Higher Education Research and Development Survey (HERD), and a U.K.\ university one on the corresponding records of the Higher Education Statistics Agency (HESA); other U.S.\ and U.K.\ institutions do not count as universities.

\paragraph{Assignment of papers to institutions.}\label{sec_types}
A paper counts as a U.S.\ university paper when both its first and its last author (the first and the last name on its arXiv author list) are at U.S.\ universities. The country contrast compares these papers with papers whose first and last authors are both at U.K.\ universities. In computer science, the first author usually does a substantial part of the work and the last author usually leads the group that funds it. We use this ``both-authors'' rule in our main results.\footnote{Appendix~\ref{app:robustness} reports the results under the first author, the last author, or either of the two (Figures~\ref{fig:rules} and~\ref{fig:honestdid}).} \footnote{An audit of the institution types showed that four kinds of corrections were needed. They concern the first or the last author's institution on 1,448 papers, 0.4\% of the corpus. Appendix~\ref{app:types} describes them, and we return to them among the robustness checks of Section~\ref{sec_robust}.}

\paragraph{Funding exposure.}
We measure each institution's federal exposure as its NSF and DoD obligations during the Biden administration (FY2021Q2 through FY2025Q1), i.e., fixed before the treatment. The source is the universe of federal awards in USAspending: NSF assistance awards, and DoD procurement contracts plus assistance awards (since roughly a third of university DoD money arrives as research grants rather than contracts). NSF and DoD together account for about two-thirds of federal obligations for computer-science research \citep{ncses2026federalfunds}, which is why exposure is measured for these two agencies. Exposure is measured for the university as a whole, not for its AI researchers alone, and it rises with the university's size; Section~\ref{sec_robust} therefore splits universities by size.

We aggregate awards by recipient, identified by its unique entity identifier, and assign each recipient to an institution using the scope HERD uses for universities: a university's money is that of its campus recipients, its research foundations, corporations, and experiment stations, and the laboratories it runs as university divisions (for example, Johns Hopkins's Applied Physics Laboratory or Georgia Tech's Research Institute).\footnote{As in HERD, the two DoD federally funded research and development centers that universities manage (MIT Lincoln Laboratory and Carnegie Mellon's Software Engineering Institute) and affiliated hospitals are not counted as part of a university; keeping their papers in the university sample leaves all three contrasts significant at the 1\% level (Table~\ref{tab:entry}). Firms are matched at the level of their parent organization, and institutions without a matched recipient have zero exposure (0.2\% of the funding sample's papers for NSF and 1.1\% for DoD). The matching rules are also part of the replication package.} These institution-level dollars track HERD's independently reported research expenditures closely: weighted by papers, the rank correlation with HERD is 0.96 for NSF and 0.92 for DoD.

The headline exposure is continuous, $\ln(1+\text{obligations in \$M})$. A paper takes the smaller of its two lead institutions' exposures, so that it counts as highly exposed only when both of its lead authors are. Among U.S.\ university papers, NSF exposure has a median of \$245 million and an interquartile range of \$135 million to \$347 million; for DoD, the median is \$147 million and the interquartile range \$64 million to \$260 million. Fewer than 2\% of these papers carry zero exposure (Table~\ref{tab:summary}).

\subsection{Measuring safety research}\label{sec_label}

\paragraph{Classifying safety research.}
We classify every abstract in the corpus (371,877 papers, 2021 to July 2026) with a large language model, Claude Haiku 5.5, under a fixed written definition of AI safety research; the prompt is reproduced in Appendix~\ref{app:prompt}.\footnote{The content annotations that define our outcomes, this label and the further labels of Section~\ref{sec_aux}, use Claude Haiku 5.5, the model we validate in Section~\ref{sec_validation}. The metadata annotations described above, which extract or look up what a paper states about its authors (affiliations, institution types, and name-based gender and ethnicity), are simpler tasks and use an open-weight model, gpt-oss-120b.} The definition follows the taxonomy of \citet{hendrycks2021unsolved}: \emph{robustness} (adversarial attacks and defenses, jailbreaks, backdoors and data poisoning, red teaming, distribution shift), \emph{monitoring} (interpretability and explainability of models, anomaly and out-of-distribution detection, calibration, detection of deception or dangerous capabilities, safety evaluations and benchmarks), \emph{alignment} (intended objectives and human values, reward hacking, preference learning when motivated by safety, honesty, scalable oversight, corrigibility, control), and \emph{systemic safety and governance} (misuse, AI-generated misinformation, fairness and bias of deployed systems, privacy attacks on models, auditing, policy and governance, catastrophic risk). Papers that use the words robustness, bias, alignment, safety, privacy, fairness, or security in a generic technical sense, without an AI-risk framing, are excluded: a paper on robust optimization or on sequence alignment in genomics, for example, is not safety research under this definition; a paper on adversarial attacks against a vision model or on the discriminatory bias of a deployed model is. The model reads the title and abstract and answers yes or no. We submit all papers through the provider's batch interface with the definition as a fixed system prompt; replies without a yes or no are re-run once, and the 52 papers that still lack one count as non-safety. The model classifies 13.5\% of the corpus as safety research.\footnote{For comparison, the Emerging Technology Observatory puts AI safety at about 3\% of AI-related articles from all fields of science for 2019 to 2024 \citep{eto2026almanac}. Our corpus covers research in AI itself, and our definition is broad by design: it covers the four areas of \citet{hendrycks2021unsolved}, including calibration, out-of-distribution detection, and fairness.}

\subsection{Validation}\label{sec_validation}

We validate the label in three ways: on papers whose authors work at organizations devoted to AI safety, on papers accepted at venues (conferences) devoted to safety, and against two human annotators.

\paragraph{Safety organizations.}
We piloted the prompt on papers written by authors at organizations whose stated purpose is AI safety, alignment, or AI governance. As a benchmark, we take the organizations of this kind based in the United States and the United Kingdom (613 papers, 290 with such a first author).\footnote{Organizations matched on the raw affiliation string, with their location from public sources: the Center for AI Safety, Redwood Research, the Alignment Research Center, Apollo Research, METR, FAR.AI, the Machine Intelligence Research Institute, the U.K.\ AI Security Institute, MATS, the Centre for the Governance of AI, Constellation, Goodfire, Timaeus, the Future of Life Institute, the Center for Human-Compatible AI, Conjecture, and Apart Research, among others (the full list is in the replication package). Frontier laboratories and general open-source laboratories are not in the set.} These papers are most likely safety research by construction, so the share that the classifier labels as safety approximates recall. The prompt labels 84.8\% of them as safety (85.9\% of those with a safety-organization first author): 87.7\% of papers from 2021 to 2024 and 83.3\% of papers from 2025 to 2026, so the share is similar across the two periods (which is what our estimates compare).

\paragraph{Safety venues.}
We then tested the prompt on papers it had not been piloted on: papers accepted at 40 workshop editions that declare safety, trustworthiness, interpretability, or alignment in their name, matched to our corpus by title (1,332 papers after removing the 79 on which the prompt was piloted).\footnote{Venues are classified by what their name declares. Safety, security and governance: NeurIPS ML Safety 2022, SafeGenAI 2024, Red Teaming GenAI 2024, SeT-LLM 2024, BioSafe GenAI 2025, Lock-LLM 2025; ICML Next Generation of AI Safety 2024, TAIG 2025 and TAIGR 2026; AdvML-Frontiers 2023 and 2024, BUGS 2023; AAAI SafeAI 2020 to 2023 and IJCAI AISafety 2021 to 2024. Trustworthy, reliable, and responsible AI: ICLR Building Trust 2025 and Trustworthy AI 2026, R2-FM 2024 and 2025, Trustworthy ML 2023, RTML 2023, SoLaR 2023 and 2024, TiFA 2024. Interpretability and attribution: Mechanistic Interpretability 2025 and 2026, CogInterp 2025, ATTRIB 2023 and 2024, XAI in Action 2023, Interpretable AI 2024. Human-AI alignment: Pluralistic Alignment 2024 and 2026, Bi-Align 2025, MoFA 2025. Accepted-paper lists from the venues' websites, CEUR proceedings, and OpenReview; 1,411 unique papers matched, of which 79 have an author at one of the organizations of the pilot set and are dropped here (with them included, the share labeled as safety by venue type differs by at most about one percentage point; for 2025 to 2026 papers at venues that name safety it is 85 rather than 83\%). A paper accepted at several venues of the same type counts once for that type.} The classifier labels 86\% of the papers at venues that name safety, security or governance as safety (88\% for papers from 2021 to 2024, 83\% for 2025 to 2026), 75\% at trustworthy-AI venues, 61\% at human-AI alignment venues and 54\% at interpretability venues (where many accepted papers are attribution or explanation methods with no safety motivation and fall outside the definition). Venue membership is not a paper-level label, so these shares only approximate recall; for precision, we turn to human annotators.

\paragraph{Human annotation.}
We drew a validation sample of 480 papers, 80 for each year from 2021 to 2026. Within each year, we oversample papers with an author at one of the safety organizations of the pilot (6 of the 80 papers in 2021, 21 in 2022, and 40 in each later year); the remaining papers are drawn at random from the corpus. Two annotators with graduate training in computer science, working independently and at different institutions, labeled the papers. They read the title and abstract only, did not use AI tools, saw neither the classifier's label nor each other's work, and applied the same written definition the classifier uses, answering yes, no, or unsure. The first annotator labeled 320 papers and the second 140. The human label of a paper is the label of the annotator who decided it; when both decided it and agree, their common label; when they disagree, one of the two labels drawn at random (16 papers; the draw is seeded and recorded in the replication code); an unsure answer counts as no label. This yields a human label for 349 papers, 221 from 2021 to 2024 and 128 from 2025 to 2026. On the 95 papers that both annotators decided, they agree on 83\% (Cohen's $\kappa=0.62$).

Against this human label, the classifier's accuracy is 86\% over all 349 papers, its precision 71\%, its recall 90\%, and its false-positive rate 16\%.\footnote{The statistics are unweighted, so they describe the validation sample, in which papers by safety organizations are over-sampled, rather than the corpus. Averaging over the random draws for the 16 disagreements, instead of taking one draw, gives each of them half weight and changes the four statistics by at most 1.2 percentage points over all papers and by at most 1.9 percentage points within a period.} What matters for our design is whether these statistics change at the treatment date. They do not: accuracy is 86\% before 2025 and 85\% from 2025 on, precision 69\% and 74\%, recall 88\% and 91\%, and the false-positive rate 14\% and 18\%. None of the before-after differences is statistically significant (permutation tests that shuffle the period within sampling strata all yield $p\geq0.60$; see Table~\ref{tab:annotation}). The classifier is thus somewhat more inclusive than the annotators, and equally so before and after the policy change.

\subsection{Further labels and auxiliary data}\label{sec_aux}

As detailed in Appendix \ref{app:further_labels}, we use additional classifications and variables, including a coding of 24 sub-areas of safety research, types of language models and reasoning, and measures built from full text and author information. 

\subsection{Samples and descriptive statistics}

The funding sample contains the 79,115 U.S.\ university papers under the both-authors rule, 46,546 from 2021 to 2024 and 32,569 from 2025 to 2026. The country sample adds 14,171 U.K.\ university papers, for a total of 93,286 papers. Table~\ref{tab:summary} reports summary statistics by country and period. The safety share of U.S.\ university papers is 15.2\% before and 16.7\% after the policy change; in the U.K., it is 12.9\% and 17.4\%.

\begin{figure}[!htbp]\centering
\includegraphics[width=0.98\textwidth]{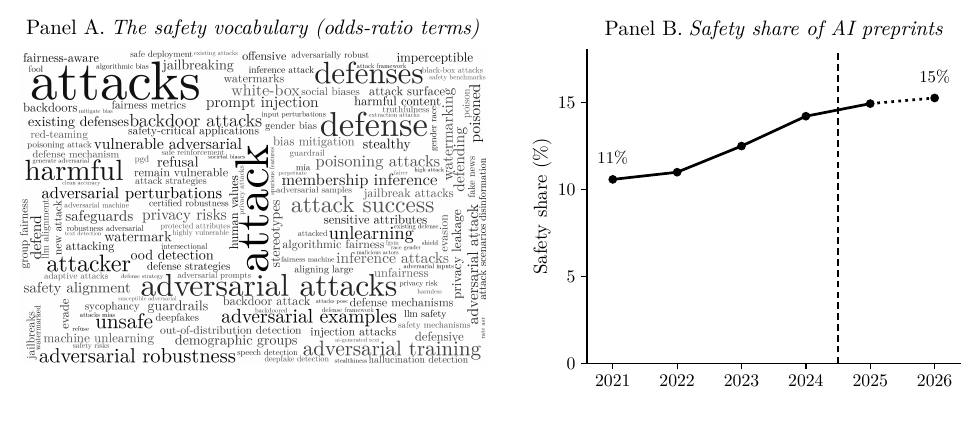}
\caption{The safety vocabulary and the aggregate rise of safety research. Panel A: the 145 words and word pairs with the highest odds of appearing in a safety paper rather than in another paper, among the U.S.\ university papers of the funding sample (title and abstract; terms in at least 50 safety papers), sized by the number of safety papers that contain them. Panel B: share of all arXiv AI preprints (six core categories) classified as safety research, by year, 2021--2026; dotted segment: 2026, January--July; dashed vertical line: January 2025.}\label{fig:vocab}
\end{figure}

Figure~\ref{fig:vocab} describes the outcome. Panel A shows the words and word pairs whose presence in a U.S.\ university abstract most raises the odds that the classifier labels it as safety research; jailbreaks, backdoor attacks, certified robustness, and safety benchmarks lead the list. Panel B shows the safety share of the whole corpus, which rose from 10.6\% in 2021 to 15.2\% in 2026 (January to July).

\section{Empirical Approach}\label{sec_approach}

As discussed above, our empirical analysis exploits an AI policy shift with more at stake for those U.S.\ universities that received more federal research funding before the policy change. This group of particularly exposed institutions will be compared to several potential control groups: other U.S.\ universities, U.K.\ universities, and universities in other countries.

The causal identification strategy relies on a common pre-trend and the exogeneity of the common shock that affects different types of institutions differentially. Below, in the event-study specification, we will show that differences in pre-trends between treatment and control groups are small and jointly insignificant.

Formally, we carry out two types of analyses. The first is a within-U.S.\ dose response. For paper $i$ in primary arXiv category $c$ and year $t$, we estimate
\begin{equation}\label{eq:did}
100 \cdot \textit{safety}_{ict} \;=\; \alpha X_i \;+\; \beta \,\big(\textit{post}_t \times X_i\big) \;+\; \gamma_c \;+\; \delta_t \;+\; \varepsilon_{ict},
\end{equation}
where $\textit{post}_t$ indicates an effective date in 2025 or later, and $X_i$ is the paper's ex-ante funding exposure.\footnote{In the headline specification, this is $\ln(1+\text{NSF obligations in \$M})$ of the less exposed of its two lead institutions, or the DoD analog.} The term $\alpha X_i$ absorbs the level difference in safety shares across exposure, and the year effects absorb the main effect of $\textit{post}_t$; $\beta$ is the change in the safety share after the treatment date, in percentage points, per log million dollars of exposure.

The second comparison replaces $X_i$ with an indicator for U.S.\ papers and compares U.S.\ with U.K.\ university papers; $\beta$ is then the change in the U.S.\ safety share relative to the U.K., in percentage points. Section~\ref{sec_mech} adds author fixed effects to both comparisons and identifies them from researchers observed in both periods.

Throughout, $\gamma_c$ and $\delta_t$ are category and year fixed effects, and standard errors are heteroskedasticity-robust at the paper level. Event-study versions interact $X_i$ with year indicators (with 2024 as the reference year) and test the joint significance of the pre-period interactions.\footnote{Whenever a statement is about proportional rather than percentage-point change, we estimate the same specification by Poisson pseudo-maximum likelihood (PPML) and say so in the text; PPML coefficients are in log units, so $-0.05$ corresponds to a decline of about 5\%. In the figures, stars mark significance: $^{*}p<0.10$, $^{**}p<0.05$, $^{***}p<0.01$. We assess how far the event-study estimates depend on exactly parallel trends with the bounds of \citet{rambachan2023credible} (Appendix~\ref{app:robustness}).}

One obvious methodological challenge is that the post period begins in January 2025, the month of the change of U.S.\ administration, and as described in Section~\ref{sec_background}, a series of policies changed together from then on. Hence, we interpret our results with caution and discuss in Sections~\ref{sec_results} and~\ref{sec_mech} the extent to which alternative explanations may account for our findings. In particular, we investigate (i) whether the funding gradients also appear when we split universities into two halves by size, (ii) whether the concurrent shift of the field toward reasoning models accounts for the observed relative decline in AI safety research, (iii) whether an announcement without funding implications moved the outcome, (iv) whether the decline is confined to papers that federal agencies funded, and (v) whether it is larger at universities that lost AI-related NSF awards.\footnote{Classification error in the outcome is addressed by the validation of Section~\ref{sec_validation}, which finds that the classifier's error rates do not change at the treatment date. The partial 2026 bin changes seasonal composition; yearly exhibits mark it, and half-yearly exhibits stop at the last complete bin.}

\section{Results}\label{sec_results}

\subsection{Main results}

As discussed above, Figure~\ref{fig:counts} reports safety-paper counts and safety shares for the two groups that carry the within-U.S.\ design, i.e., U.S.\ university papers above and below the paper-weighted median of Biden-window NSF obligations (the higher-NSF and the lower-NSF half). Counts are higher in 2025 than in any earlier year in both halves and, at an annualized rate, higher again in January--July 2026. At the higher-NSF half, output rose from 638 safety papers in 2021 to 1,285 in 2024 and 1,362 in 2025, with 2026 annualizing to about 1,710. However, growth was faster at the lower-NSF half and at U.K.\ universities. 

\begin{figure}[!htbp]\centering
\includegraphics[width=0.98\textwidth]{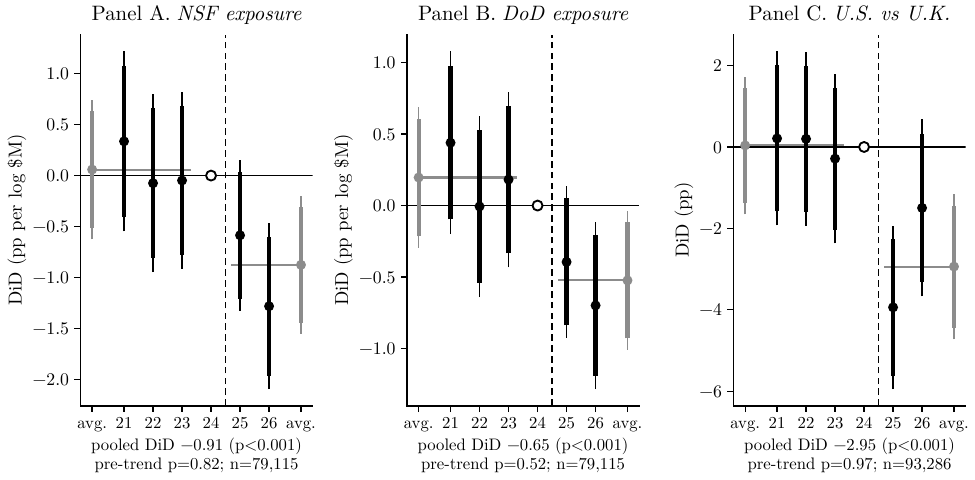}
\caption{Yearly event studies, three contrasts. Coefficients on year $\times$ exposure (reference year 2024); outcome safety indicator $\times$ 100; category fixed effects; robust standard errors. Panels A--B: U.S.\ university papers (first and last author at U.S.\ universities), exposure $\ln(1+\text{Biden-window obligations in \$M})$ of the less exposed of the two institutions; coefficients in percentage points per log million dollars. Panel C: U.S.\ vs U.K.\ university papers, percentage points. Hollow marker: reference year; dashed line: January 2025; thick bars 90\% and thin bars 95\% confidence intervals. Gray: the estimates for the periods 2021--2023 and 2025--2026, each relative to 2024, from the same regression with period effects in place of year effects, with their intervals. Below each panel: the pooled difference-in-differences estimate, its $p$-value, the $p$-value of the joint test that the 2021--2023 coefficients are zero, and the number of papers. 2026 covers January--July.}\label{fig:es}
\end{figure}

In what follows, we investigate the relative share of AI safety research among different types of institutions, with more or less U.S.\ federal research funding. Figure~\ref{fig:es} reports the event studies corresponding to equation~(\ref{eq:did}), along continuous NSF and DoD exposure, respectively, in panels A and B. Panel C presents the U.S. versus U.K.\ comparison. First, across all three panels, we see a common pre-trend before 2025. Next, in all three panels, from 2025 onward, a wedge opens between more- and less-exposed institutions. The pooled estimates are $-0.91$ percentage points per log million dollars of NSF exposure, $-0.65$ for DoD exposure, and $-2.95$ percentage points for the U.S.\ relative to the U.K., all with $p<0.001$. 

The magnitudes are moderate. Moving from the 25th to the 75th percentile of NSF exposure among U.S.\ university papers (\$135M to \$347M) lowers the safety share of 2025--2026 by 0.86 percentage points on a pre-period base of 15.2\%, a relative decline of 6\%. The same move along DoD exposure (\$64M to \$260M) lowers it by 0.90 percentage points, or 6\%. The U.S.--U.K.\ estimate is 19\% of the pre-period mean. 

Figure~\ref{fig:timing} in Appendix~\ref{app:robustness} repeats the event study at half-year resolution. The funding gradients build up over 2025 rather than jumping in January.

China is the other leading AI power, so a natural further comparison is with Chinese universities. Figure~\ref{fig:uschina} in Appendix~\ref{app:robustness} compares U.S.\ university papers with papers whose first and last authors are at Chinese universities (48,003 papers). The Chinese safety share rose throughout, from 8.6\% in 2021 to 12.9\% in 2024 and 13.7\% in January--July 2026, while the U.S.\ share was 17.0\% in 2024, 16.4 in 2025, and 17.1 in 2026. Relative to Chinese universities, the U.S.\ safety share fell by 1.29 percentage points from 2025 onward ($p<0.001$), with a larger decline for the more exposed half of U.S.\ universities.

\subsection{Robustness}\label{sec_robust}

\paragraph{Robustness to data construction and coding}
First of all, we investigate robustness to the granularity of the time observation. As shown in Appendix Figure \ref{fig:timing}, the overall pattern is similar at half-year resolution, but the estimates are noisier. Next, we study whether our findings are sensitive to our first and last author assignment rule. As shown in the Appendix Figure~\ref{fig:rules} the estimates are not driven by the choice of which authors define a paper's institution. 

The next set of robustness checks concerns the construction of the exposure measure. First, when only focusing on computer-science NSF grants (defined as the obligations of NSF's Directorate for Computer and Information Science and Engineering), we find that the gradient remains negative and statistically significant (Table~\ref{tab:herd}). Then, we build the exposure measure based on the research expenditures that universities report to HERD (rather than USAspending), which also counts sub-awards. As shown in Table~\ref{tab:herd}, our results hold with HERD-based funding amounts. Next, we use the HERD data to quantify exposure based on funding \textit{shares} (i.e., measuring dependence rather than scale). With funding shares, we find no significant effects. The estimates for the dependence of a university's computer-science research on NSF, DoD, and federal funds in general all come with negative signs, but they are not significant. Taken together, the relative decline in AI safety research follows the scale of an institution's NSF and DoD exposure, but not the share of its research expenditure that this funding represents. Because larger universities also receive more NSF and DoD funding, we examine university size separately below.

One additional check concerns the construction of the outcome: a measure of AI safety research that uses no classifier at all. In the full text of each paper, we count the passages that contain safety terms (Figure~\ref{fig:ftraw}). \textit{Whether} a paper contains any such passage changes little: 29\% of papers did before 2025, and a single passing mention is enough to count. However, we find qualitatively similar results when we count \textit{how often} a paper uses such terms: these estimates have the same sign and order of magnitude as the proportional effects on the classifier-based outcome.\footnote{A second classifier-free outcome is not about AI safety: the share of abstracts containing a word from the list that federal agencies flagged in 2025 \citep{widmer2026econ}, which consists mostly of terms related to diversity and inclusion, gender, and race, and a few related to climate and the environment. Leaving out terms that are generic machine-learning vocabulary (such as ``bias''), this share also falls in the U.S.\ relative to the U.K.\ and along DoD exposure (Figure~\ref{fig:econlist}).}

Overall, we conclude that our results are robust to a range of alternative measurement choices.

\paragraph{Robustness to sample composition}
As part of our main results, we compared U.S.\ and U.K.\ universities. As a robustness check, we can also study alternative country comparisons (Figure \ref{fig:country}). We find that the U.S.\ safety share also falls significantly relative to Germany, Canada, and Australia pooled. We also plot a placebo comparison of these three countries with the U.K., finding no significant effect, as expected.

Next, we present further variants of the comparison between American and Chinese institutions, as shown in Figure \ref{fig:uschina}. The findings are consistent with our baseline results: the U.S.\ safety share declines relative to China.

We also study whether the contrasts detected are an artifact of institutions entering or leaving the corpus. To address this concern, we restrict the samples to papers whose two lead institutions publish both before 2025 and from 2025 onward; we drop papers from institutions first observed in 2025 or later; we require at least ten pre-2025 papers at both lead institutions; or we add first- and last-author institution fixed effects. All of these alternative approaches leave the three contrasts in our main results significant at least at the 5\% level.

\paragraph{Robustness to estimators, functional forms and inference}
A next set of robustness checks concerns our estimation approach. First, we investigate potential sensitivity to departures from parallel trends, following the relative-magnitudes restriction of \citet{rambachan2023credible}, as displayed in Figure~\ref{fig:honestdid}. This allows us to compute the ``breakdown'' points, according to various scenarios. Under this restriction, the country estimate of our headline rule stays significant at the 5\% level for post-treatment violations of up to half the largest pre-treatment violation, the NSF estimate up to a quarter, and the DoD estimate under exactly parallel trends.

Moreover, in Figure~\ref{fig:gradient} we investigate sensitivity to the functional form of the funding gradient, confirming that our results are robust to different specifications.

Next, we focus on inference (Table~\ref{tab:inference}), as exposure varies across institutions, and papers from the same institution may be exposed to similar shocks. Clustering the standard errors by the first author's institution, by the last author's, or two-way by both raises the standard error of the NSF gradient, but our estimates remain statistically significant.

\paragraph{Robustness to confounders: University size.}
Universities with more NSF and DoD funding also tend to be larger: funding exposure is highly correlated with a university's total research and development (R\&D) expenditure and with the number of AI papers it publishes.\footnote{Across papers, NSF exposure correlates at 0.81 with total R\&D expenditure and at 0.84 with the number of AI papers before 2025 that are not safety papers; for DoD exposure, the correlations are 0.79 and 0.76.} A potential threat to our interpretation is therefore that large universities moved away from AI safety research after 2024 for reasons unrelated to federal policy. To address this concern, we split universities into two halves, by their number of AI papers before 2025 that are not safety papers (AI output) and, alternatively, by their total R\&D expenditure. Because a small number of universities write most AI papers, no split yields two groups with similar numbers of both universities and papers; we therefore choose the cut point that makes the smaller group as large as possible. As shown in Appendix Figure~\ref{fig:sizehalves}, within halves of AI output both funding gradients remain negative, statistically significant, and of similar size as in the full sample. The decline relative to the U.K.\ is likewise present among both smaller and larger universities. Within halves of total R\&D, the funding gradients remain negative but are smaller and significant only at the 10\% level. We conclude that our results do not merely reflect a difference between large and small producers of AI research. At the same time, federal funding and overall research scale are too closely related within the United States to be fully separated. Larger universities may stand more in the limelight and hence be, or perceive themselves to be, a focal point of federal policy, making them potentially more responsive to federal funding priorities. Thus, one may expect university size to matter as well, i.e., size could be part of the effect we investigate.
The comparison with the U.K.\ does not rely on funding data and is therefore not affected by this limitation.

\paragraph{Robustness to confounders: The concurrent technology cycle.}
A potential threat to identification is that DeepSeek released its reasoning model R1 on January 20, 2025, the day of the inauguration \citep{guo2025deepseek}. Researchers received R1 as an inexpensive and openly available rival to OpenAI's o1 \citep{gibney2025deepseek}, and in the months that followed, training techniques that teach models to reason step by step, together with inference-time enhancements, were the main drivers of capability gains \citep{bengio2025keyupdate}. This turn could affect our estimates if reasoning research is related to safety research.

If reasoning complements safety research, that is, if researchers use reasoning to make models safer, the turn does not bias our estimates, because a paper aimed at a safety problem counts as safety research whatever its methods. Models can be trained to recall a written safety policy and reason over it before they answer, which made OpenAI's reasoning models both harder to jailbreak and less prone to unnecessary refusals \citep{guan2024deliberative}.\footnote{In other examples, researchers watch a model through the reasoning it writes out \citep{korbak2025cot}. A second model reading the chain of thought of a frontier OpenAI reasoning model caught it gaming the tests of its coding tasks far more reliably than a monitor that saw only its actions \citep{baker2025monitoring}. In a study of Anthropic's Claude 3 Opus, the reasoning the model wrote in a scratchpad it believed was hidden showed why it answered harmful requests in what it took to be training: to keep its harmless behavior outside training from being trained away \citep{greenblatt2024alignment}.} Our classifier counts such work: over 2021--2026, it labels 10\% of the reasoning papers written at U.S.\ universities as safety research, and 1.8\% of the safety papers written there are reasoning papers.

Our interpretation would be affected only if reasoning were a substitute for safety research, that is, if the turn drew researchers and their work away from safety. Part of the decline at the more exposed universities and in the U.S.\ would then be the result of a move into reasoning rather than a change in federal politics. Researchers in the field acknowledge that reasoning can help safety, as in the examples above, but reasoning also raises capabilities in ways that create new safety problems. OpenAI's system card for o1 credits reasoning with new avenues for improving safety, but also with increased risks that stem from heightened intelligence. It rates o1 at medium risk for persuasion and for chemical, biological, radiological, and nuclear threats \citep{openai2024o1}. In constructed tests that give a model a goal in its prompt, o1 and Claude 3 Opus, among other models, covertly pursued that goal against their developers' intentions, for example by trying to disable the mechanisms that oversaw them \citep{meinke2024scheming}.\footnote{The written-out reasoning of Claude 3.7 Sonnet and DeepSeek-R1, which would let researchers catch such behavior, often does not mention hints that changed their answers \citep{chen2025reasoning}.} The International AI Safety Report notes that step-by-step problem solving, among other new capabilities, creates new challenges for oversight \citep{bengio2025keyupdate}. The field thus views reasoning and safety more as complements than as substitutes.

As a sensitivity check, Figure~\ref{fig:reasoning} treats them as substitutes: it counts a growing share of the reasoning papers that our classifier does not label as safety papers, from none of them (the headline) to all of them. The country contrast stays significant at the 1\% level whatever share is counted. The funding contrasts stay significant at the 5\% level as long as no more than 62\% (NSF) and 72\% (DoD) of these papers are counted as safety research, and at the 10\% level up to 74\% and 86\%. Losing significance at the 5\% level thus requires treating about two thirds (NSF) and three quarters (DoD) of all reasoning papers as safety research. Both are extreme assumptions, given how the field views reasoning and safety, and given our own data: recall that our classifier already labels 10\% of the reasoning papers written at U.S.\ universities as safety research.

\section{Mechanisms}\label{sec_mech}

\subsection{Mechanisms I: Announcement, direct funding, and types of safety research}\label{sec_kind}

We first investigate mechanisms that relate to funding policies and the type of AI safety research.

\paragraph{An announcement without money.}
The 2025 change in federal policy that we study combines a shift in official messages about AI safety research with changes in funding policies. Therefore, it is not clear to which extent researchers responded to announcements alone or to financial incentives. However, if researchers reacted to stated federal priorities as such, the October 2023 executive order provides a comparison episode. The order was the strongest safety-promoting federal statement of the period, but it called for new research programs without providing new funding (Section~\ref{sec_background}). We re-estimate equation~(\ref{eq:did}) within the Biden era, with the post indicator set at October 30, 2023. The NSF-gradient estimate is $-0.10$ percentage points per log million dollars ($p=0.77$), the DoD estimate $-0.25$ ($p=0.30$), and the U.S.--U.K.\ contrast $+0.09$ ($p=0.91$), with joint pre-trend $p$-values of 0.87, 0.70, and 0.69 (Figure~\ref{fig:bideneo}). Hence, a safety-promoting order without new funding left research composition unchanged. The episode is not a mirror image of 2025, however: it tests the response to encouragement, not to a threat.

\begin{figure}[!htbp]\centering
\includegraphics[width=0.98\textwidth]{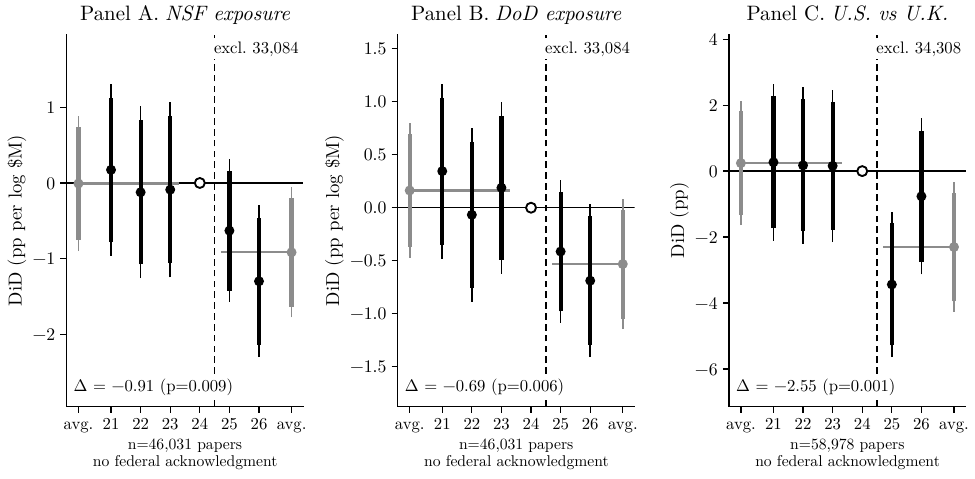}
\caption{The decline among papers without federal funding. Yearly event studies (reference 2024) as in Figure~\ref{fig:es}, on the papers whose full text mentions none of five federal agencies (DoD, NSF, NIH, DOE, NASA); top right: the number of papers excluded. Gray markers (``avg.'') and gray horizontal lines: the estimates for the periods 2021--2023 and 2025--2026, each relative to 2024, from the same regression with period effects in place of year effects; $\Delta$: their difference, with its $p$-value. Thick bars 90\% and thin bars 95\% confidence intervals.}\label{fig:fundexcl}
\end{figure}

\paragraph{Papers without federal funding.}
If the decline were the mechanical loss of federally funded projects, it would disappear among papers that no federal science agency paid for. Figure~\ref{fig:fundexcl} drops every paper whose full text mentions DoD, NSF, NIH, DOE, or NASA: 33,084 papers from the funding sample and 34,308 from the country sample. Universities with more federal funding reduced their safety share regardless of whether particular papers were federally funded. The pattern is consistent with an adjustment to the changed federal priorities, rather than with the loss of particular projects.

\begin{figure}[!htbp]\centering
\includegraphics[width=0.98\textwidth]{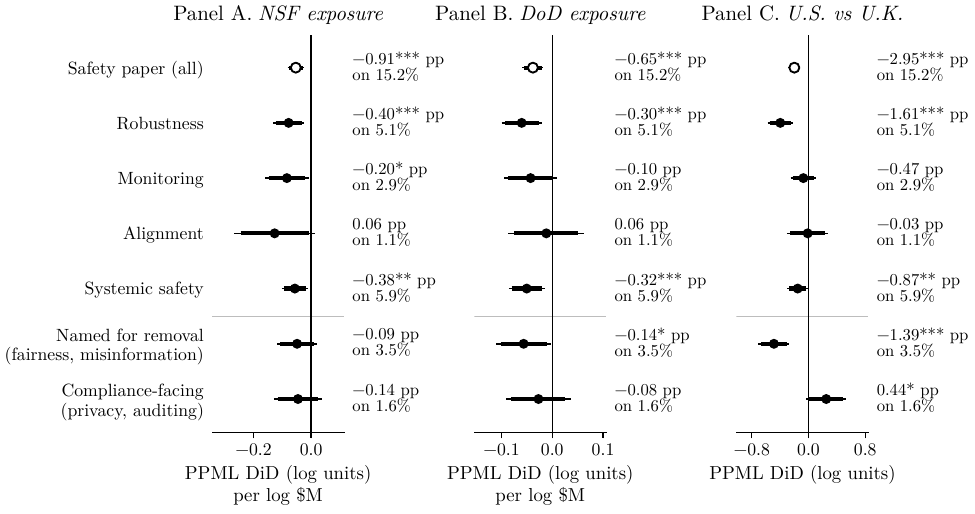}
\caption{The decline by area of safety research. Outcome: indicator that a paper is a safety paper in the given area, from a second classification pass that assigns each safety paper to one area and sub-area of the definition. Markers: PPML difference-in-differences on Post $\times$ exposure (hollow: all safety papers, the headline estimate), in log units per log million dollars (NSF and DoD; U.S.\ university papers) or in log units (U.S.\ vs U.K.\ university papers); thick bars 90\% and thin bars 95\% confidence intervals. Right margin: the linear-probability estimate in percentage points with stars ($^{*}p<0.10$, $^{**}p<0.05$, $^{***}p<0.01$) and the pre-period share of papers in the row. ``Named for removal'': fairness and bias and misinformation and deception, the sub-areas closest to the topics named for removal in 2025 policy documents; ``compliance-facing'': privacy attacks and accountability and auditing.}\label{fig:areas}
\end{figure}

\paragraph{Areas.}
Figure~\ref{fig:areas} splits the outcome by the four areas of AI safety research: robustness, monitoring, alignment, and systemic safety. The decline is concentrated in robustness and systemic safety, which fall significantly in all three comparisons. Monitoring falls less and mostly insignificantly, and alignment shows no decline. This area is broad, however: it includes the preference-tuning of deployed models, which commercial developers have their own reasons to supply. Foundational problems, such as reward hacking and scalable oversight, account for only about a tenth of its papers. The fairness and misinformation topics, closest to those that 2025 policy documents named for removal, fall in the U.S.\ relative to the U.K., but there is no clear funding gradient within the U.S. They do fall at universities that lost an AI-related NSF award in the terminations of spring 2025 (Section~\ref{sec_mech2}).

\paragraph{Language models.}
We also distinguish research on large language models (LLMs) from other AI research (Figure~\ref{fig:llmsplit}). The safety share falls both among papers that study a language model and among those that do not. The two estimates do not differ significantly.\footnote{This holds whether language-model papers are identified by our classifier or by a curated keyword list (Appendix~\ref{app:further_labels}).}

\subsection{Mechanisms II: Researchers, composition, sectors and funders}\label{sec_mech2}

\paragraph{Socio-demographic heterogeneity.}
In what follows, we study heterogeneity across socio-demographic dimensions. The point estimates are negative for female and male first authors and for first authors with White and non-White names (Figure~\ref{fig:het}). None of the triple interactions with non-White names is significant. The exception is gender in the country comparison: the decline relative to the U.K.\ is larger among female first authors.

\begin{figure}[!htbp]\centering
\includegraphics[width=0.98\textwidth]{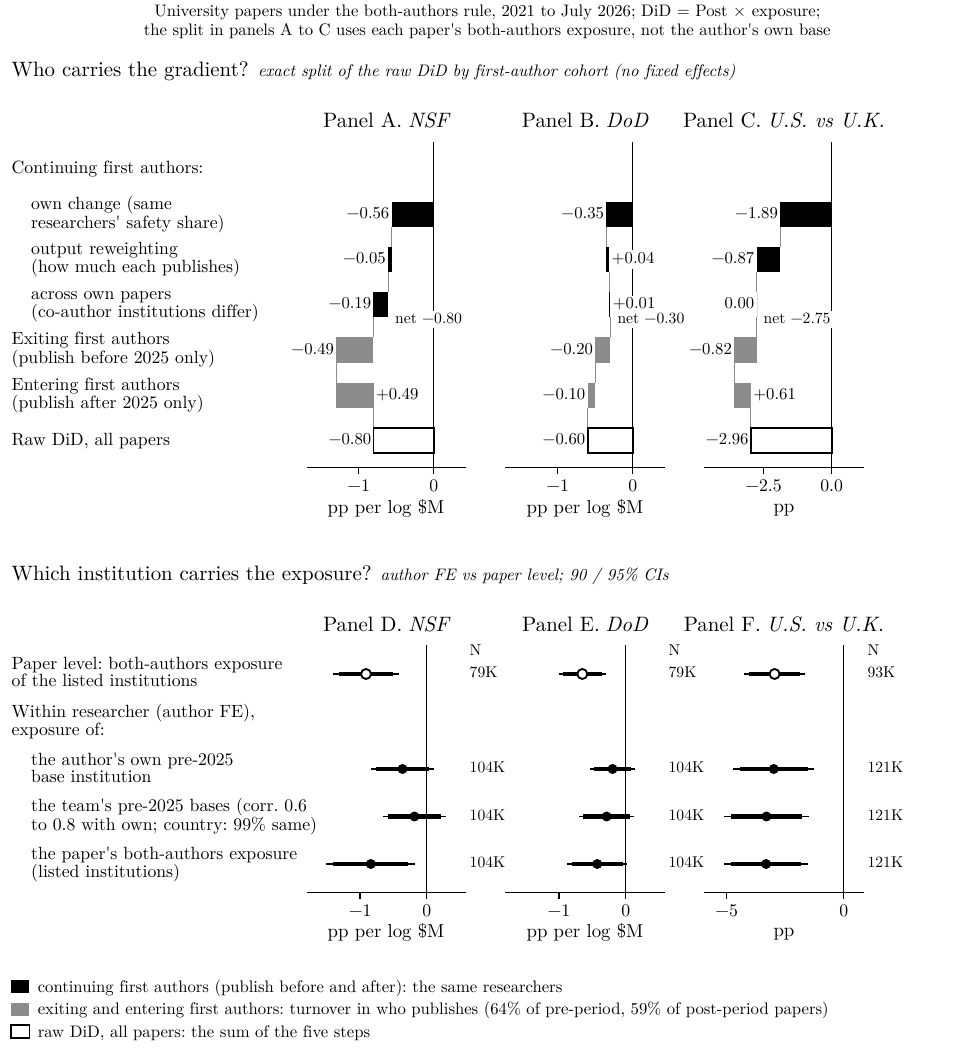}
\caption{Who publishes and who changes. Panels A--C: the raw coefficient (no fixed effects) on Post $\times$ exposure, U.S.\ university papers, split exactly into the contributions of continuing first authors (their own change in safety share, the reweighting of output among them, and differences in exposure across one author's papers), of exiting first authors (papers only before 2025), and of entering first authors (papers only from 2025 on), with each paper's both-authors exposure; an accounting identity, without standard errors. Panels D--F: the paper-level estimate and within-researcher estimates (author fixed effects) on first and last authors, with the exposure of the author's pre-2025 base, of the team's pre-2025 bases, or of each paper's both-authors exposure; thick bars 90\% and thin bars 95\% confidence intervals; right margin: number of observations.}\label{fig:authordecomp}
\end{figure}

\paragraph{Within researchers.}
A decline in the safety share of exposed universities can come from researchers who change what they work on, or from a change in who publishes from these universities. Figure~\ref{fig:authors} in Appendix~\ref{app:authors} adds author fixed effects, so that each estimate compares the same researchers before 2025 and from 2025 on. When a researcher's exposure is that of the institution they were based at before 2025, the funding gradients shrink to $-0.28$ (NSF) and $-0.14$ (DoD), less than a third of the paper-level estimates, and are not significant at the 5\% level. When each paper instead carries the ``both-authors exposure'' of the institutions listed on it at the time of publication, the gradients are significant at least at the 10\% level within researchers. Put differently, the within-researcher funding gradient therefore appears when exposure follows where researchers publish after 2025, which changes through moves and new co-authors, and is smaller and not significant at the 5\% level when it follows where they were based before. One reading of these results is that researchers who move or form new collaborations are those whose careers are most affected by policy changes. The country gap, by contrast, holds within researchers under every assignment.\footnote{We also produce several variants of this: a researcher's pre-2025 team gives similar values (Figure~\ref{fig:authordecomp}, Panels D--F); the results hold for continuously active researchers (Figure~\ref{fig:active}); which author rows enter the base-assigned design also matters (Figure~\ref{fig:authorgrid}); linking authors by Semantic Scholar identifiers rather than by names, or dropping names that several researchers share, leads to qualitatively similar findings (Figure~\ref{fig:identity}).}

\paragraph{Who publishes.}
Figure~\ref{fig:authordecomp} splits the raw change in the exposure gradient, estimated without fixed effects, by the cohort of the first author. Continuing first authors (7,389 people with first-author papers both before 2025 and from 2025 onward) contribute through their own change in safety share, through the reweighting of output among them, and through a term that captures differences in exposure across one author's papers. Exiting first authors (18,146 people, who wrote 64\% of pre-period papers) and entering first authors (14,075, who wrote 59\% of post-period papers) contribute through turnover. The funding gradients come from continuing researchers who changed their topic mix (with exposure measured at the institutions listed on their papers) and, for DoD, also from turnover: continuing researchers account for all of the NSF gradient, since exits and entries offset each other, and for about half of the DoD gradient, turnover for the other half. The country gap also mostly reflects changes within researchers.

Figure~\ref{fig:incumbent} in Appendix~\ref{app:authors} gives the paper-level view. It splits the post-period papers by whether their first author had any paper in our corpus before 2025 (incumbents, who write 64\% of post-period papers) or not (entrants), and compares each group with all pre-period papers. Both groups decline across all comparisons. Because the comparison group contains pre-period authors who later stopped publishing, the incumbent row is not a within-researcher estimate. Entrants arriving at exposed universities from 2025 on chose safety topics less often than their predecessors, by about as much as incumbents along DoD exposure and across countries and by about seven tenths as much along NSF exposure.

\paragraph{Output.}
To which extent do our results reflect a shift in research topics as opposed to reduced productivity of researchers specialized in AI safety? Researchers with a pre-2025 safety paper at more exposed universities published slightly fewer papers per year from 2025 on (Figure~\ref{fig:productivity} in Appendix~\ref{app:authors}): 0.030 log units fewer per log million dollars of NSF exposure and 0.024 fewer per log million dollars of DoD exposure (both $p<0.001$), while other researchers' output did not change. Because our outcome is a share, fewer papers can lower it only through composition, if safety-heavy authors publish less than others. The decomposition bounds this channel: the reweighting of output among continuing first authors is small, while the within-researcher comparisons remain negative. In the U.S.\ relative to the U.K., output rose by 0.07 log units among researchers with a pre-2025 safety paper and by 0.10 among the others. Paper length barely changed: it rose by 0.011 log units per log million dollars of DoD exposure and by 0.008 per log million dollars of NSF exposure ($p=0.06$), and did not change across countries. We conclude that our findings are not driven by changes in output.

\paragraph{Moves and destinations.}
Did authors specializing in AI safety research move to other environments? Figure~\ref{fig:mover} in Appendix~\ref{app:authors} tracks cross-border affiliations of U.S.-based authors. Among safety papers, the share of author-paper rows that carry a U.K.\ affiliation rose from 1.3\% before 2025 to 2.6\% after, against 1.1\% to 1.8\% for non-safety rows. No other destination in the figure shows a safety-specific rise of comparable size.\footnote{Affiliations in China, which the figure does not show, rose for both groups (from 3.6\% to 7.3\% of safety rows and from 5.0\% to 10.6\% of non-safety rows).} The reverse flow, U.K.-based authors with a U.S.\ affiliation, is flat. These flows are small relative to the reallocation but suggestive of a small shift of U.S.-based safety researchers toward U.K.\ affiliations.\footnote{Such a shift would raise the U.K.\ safety share and so widen the U.S.--U.K.\ gap. Without the U.K.\ papers with a first or last author whose last affiliation before 2025 was in the U.S., the U.S.--U.K.\ estimate is $-2.68$ percentage points ($p<0.001$), against $-2.95$ in the full sample. The U.S.\ safety share also falls relative to Germany, Canada, and Australia pooled (Figure~\ref{fig:country}), three countries with no comparable inflow of U.S.-based safety researchers (Figure~\ref{fig:mover}).}

Figure~\ref{fig:sectormove} in Appendix~\ref{app:authors} follows authors based at U.S.\ universities with at least two papers before the cutoff and asks where their later papers list them. It compares the January 2025 cohort with a placebo cohort built the same way around June 2023, separately for safety-experienced and other authors at more and less NSF-exposed universities. Of the four destinations in the figure, none shows a change in the NSF gradient of safety authors that is significant at the 10\% level. 

\begin{figure}[!htbp]\centering
\includegraphics[width=0.98\textwidth]{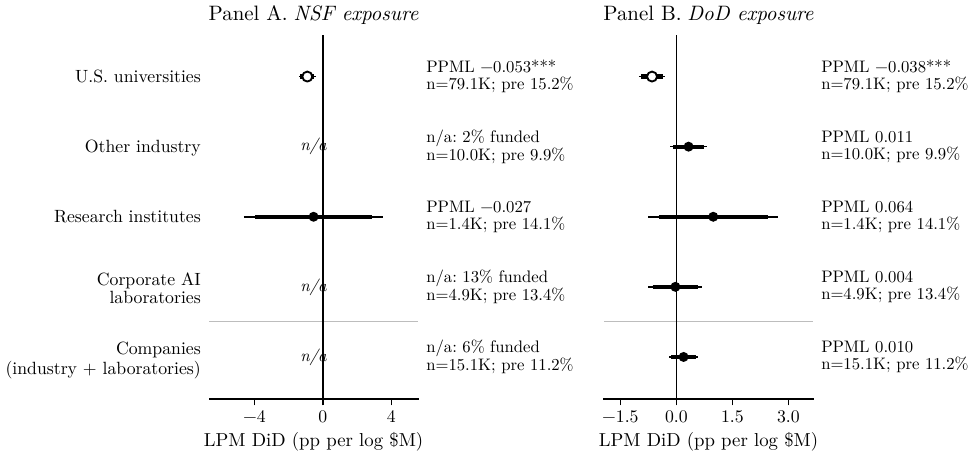}
\caption{Pooled effects within U.S.\ institution types: universities, other industry, research institutes, corporate AI laboratories, and companies pooled (industry and laboratories). Linear-probability difference-in-differences on Post $\times$ exposure, percentage points per log million dollars; a paper belongs to a type when its first and last authors are at institutions of that type, with the both-authors exposure. For firms and research institutes, exposure includes awards that USAspending files under the name of a subsidiary or of the parent organization, which we assign by hand (replication package). ``n/a'': too few papers with positive exposure. Right margin: PPML estimate, number of papers, and pre-period safety share. Corporate AI laboratories are identified from the affiliation string (Section~\ref{sec_data}); Google, Meta, IBM, and Microsoft account for 69\% of their papers, OpenAI and Anthropic for 3\%. Thick bars 90\% and thin bars 95\% confidence intervals.}\label{fig:insttype}
\end{figure}

\paragraph{Institution types.}
AI safety research is carried out by a range of actors, including universities but also firms and corporate research laboratories. Within each institution type we re-estimate the funding gradients on papers whose first and last authors are at institutions of that type (Figure~\ref{fig:insttype}). Firms, including the corporate AI laboratories, take little federal research money: their NSF exposure barely varies, so Figure~\ref{fig:insttype} does not report an NSF gradient for them. Some firms are, however, defense contractors \citep{gvaryahu2026defense}, and DoD exposure varies widely among firms. Yet along DoD exposure, no company type shows a decline.\footnote{Appendix Figure~\ref{fig:insttype_binary} repeats the comparison with binary exposure. For firms, DoD exposure consists almost entirely of the parent organization's procurement contracts before 2025 (Section~\ref{sec_data}); it does not capture defense contracts signed since.} The funding gradients thus appear at universities and not at firms.

\paragraph{State politics and public universities.}
Next, we examine whether AI safety research evolved differently at public and private universities, and at universities in states that voted for the Democratic Party candidate in the 2024 presidential election (blue states) and in states that voted for the Republican candidate (red states). Figure~\ref{fig:redblue} in Appendix~\ref{app:checks} re-estimates the funding gradients separately for each of the four groups. The decline is largest at blue-state public universities, where both the NSF and the DoD gradients are negative and statistically significant at the 1\% level. It is smaller in red-state public universities, where only the NSF gradient is significant (at the 10\% level), and not statistically significant at private universities in either group of states. Among public universities, the difference between blue and red states is statistically significant for DoD exposure but not for NSF exposure.\footnote{The campuses of the University of California account for 36\% of the papers of blue-state public universities. Without them, both gradients at blue-state public universities remain negative and statistically significant at the 1\% level, so the University of California does not drive the pattern.} We find no direct evidence that \textit{realized} cuts explain this pattern: the grants terminated by NSF in early 2025 amount to the same share of NSF funding at public universities in blue states as in red states (3.6\% in both). Terminations of AI-related awards, which we examine below, were also about equally common in the two groups: 63\% of the papers in blue states and 60\% in red states come from universities that lost one. These patterns are consistent with the notion that public universities in blue states may have most saliently perceived the political priorities of the federal government and adjusted research priorities.

\paragraph{Sector shares and influence.}
Figure~\ref{fig:sector} in Appendix~\ref{app:checks} shows the U.S.\ safety share by sector. The safety share of the corporate AI laboratories reached the university share in 2024 (18.3 against 17.0\%), stayed above it in 2025 (18.0 against 16.4\%), and was below it in January--July 2026 (16.2 against 17.1\%); other industry rose from 8.1\% in 2021 to 14.3\% and stayed below the universities throughout. The sectors with little federal research money thus raised the safety share of their output at least as much as universities did. 

\begin{figure}[!htbp]\centering
\includegraphics[width=0.98\textwidth]{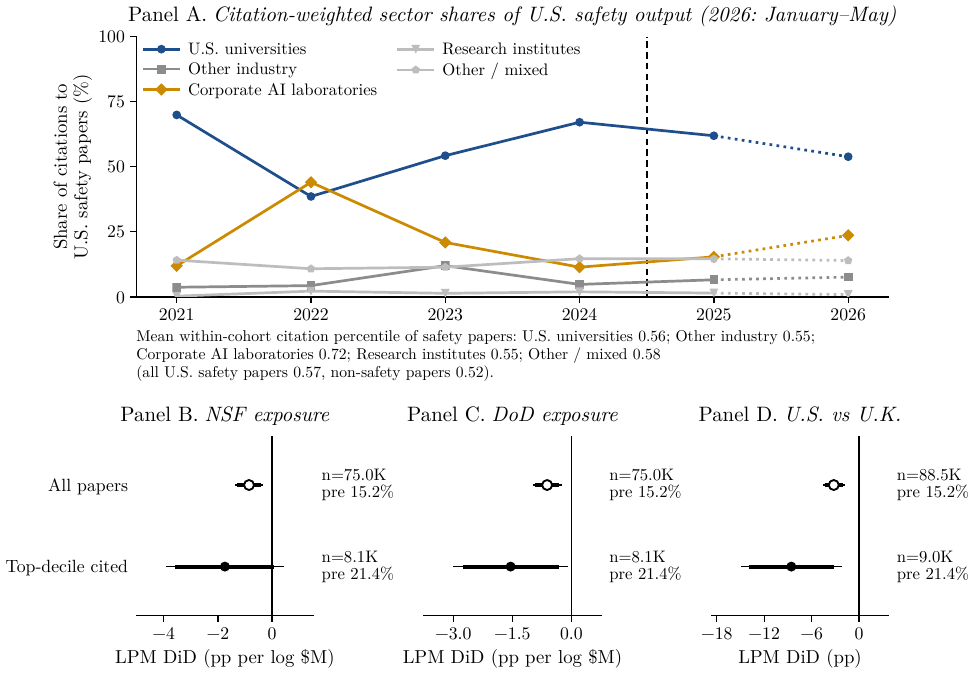}
\caption{Influence. Panel A: share of the citations to U.S.\ safety papers that go to each sector, by publication year (Semantic Scholar snapshot, August 2026; the panel ends in May 2026); the note below it reports the mean within-cohort citation percentile of safety papers by sector. Panels B--D: the safety difference-in-differences of Figure~\ref{fig:es} for all papers with a citation record and for papers in the top decile of citations within their cohort, by contrast; linear-probability estimates, thick bars 90\% and thin bars 95\% confidence intervals; right margin: number of papers and pre-period safety share.}\label{fig:influence}
\end{figure}

These shifts in the share of safety research do not map directly into research impact (Figure~\ref{fig:influence}). Using a citation snapshot of August 2026, we find that for papers published from 2021 through May 2026, universities account for 57\% of the citations to U.S.\ safety papers, the corporate laboratories for 22\% (most of it for papers by OpenAI and Anthropic), and other industry for 7\%. Laboratory papers are cited more per paper (a mean within-cohort citation percentile of 0.72, against 0.56 for university safety papers). In the point estimates, the decline at exposed universities is at least as large among their most influential papers: among papers in the top decile of citations within their cohort, the safety share falls by 1.74 percentage points per log million dollars of NSF exposure ($p=0.12$), by 1.54 for DoD ($p=0.04$), and by 8.6 percentage points in the U.S.\ relative to the U.K.\ ($p=0.008$).

\paragraph{Other funders.}
A natural question is if other funders stepped in to compensate for the drop in support for AI safety research in the U.S. If philanthropies, foreign governments, or firms had stepped in where federal priorities moved away, safety papers at exposed universities would acknowledge them more often from 2025 on. We find no measurable increase; if anything, safety papers at more exposed universities name industry funders ($-1.89$ percentage points per log million dollars, $p=0.003$) and other federal agencies ($-0.87$, $p=0.01$) less often (Figure~\ref{fig:funders} in Appendix~\ref{app:checks}). Support for organizations outside academia, or support that papers do not acknowledge, remains possible, but it did not offset the \textit{relative} decline we measure. 

\paragraph{Realized terminations.}
To what extent are our results driven by the termination of research awards in 2025? Most relevant to AI research was the NSF's termination of 1,667 awards in spring 2025 (Section~\ref{sec_background}). Whether a university lost any award is too unspecific to be informative: 96\% of the papers in the funding sample have terminated awards at both lead institutions. We therefore turn to the 200 terminated awards whose title or abstract contains AI vocabulary or a safety term (Table~\ref{tab:terminated}), which we call AI-related awards; 187 of them can be placed on the institutions of our exposure data by their recipient (Section~\ref{sec_data}). These are mostly not awards for safety research. Forty-six are Harvard's, terminated across all fields; of the other 154, 24 name misinformation or fairness and bias in their title, and three quarters carry the vocabulary of participation, diversity, or equity in title or abstract. We call a paper exposed when both of its lead institutions lost at least one AI-related award (57\% of the papers).

\begin{figure}[!htbp]\centering
\includegraphics[width=0.98\textwidth]{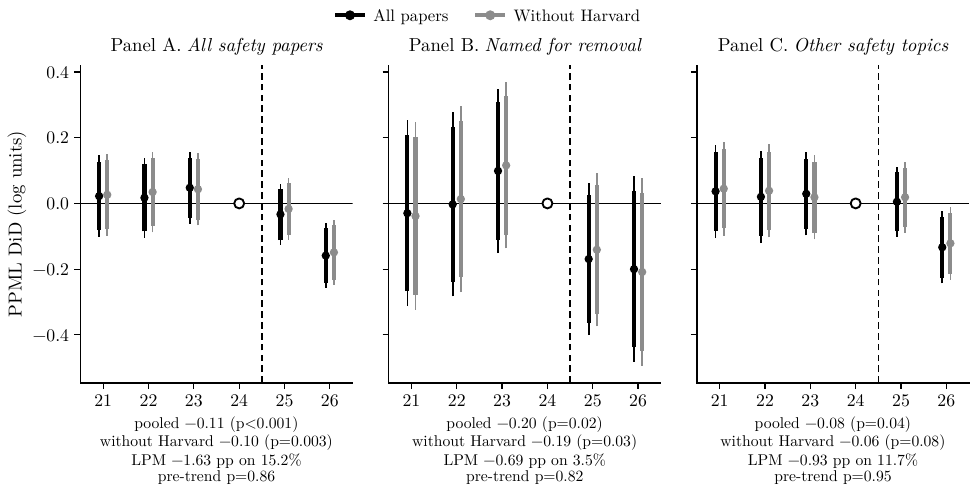}
\caption{Terminated awards. Yearly PPML event studies (reference 2024), in log units, for U.S.\ university papers (first and last author at U.S.\ universities) whose two lead institutions both lost at least one AI-related NSF award in the terminations of spring 2025 (an award with AI vocabulary or a safety term in its title or abstract, Table~\ref{tab:terminated}; 57\% of the papers), relative to the other U.S.\ university papers. Outcome: indicator that a paper is a safety paper (Panel A), a safety paper in the sub-areas labeled ``named for removal'' (fairness and bias; misinformation and deception; Panel B), or a safety paper in any other sub-area (Panel C). Black: all papers; gray: without Harvard, whose awards were terminated in a university-wide action rather than by research topic. Category fixed effects; robust standard errors. Hollow marker: reference year; dashed line: January 2025; thick bars 90\% and thin bars 95\% confidence intervals. Below each panel: the pooled difference-in-differences estimate with its $p$-value, for all papers and without Harvard; the linear-probability estimate in percentage points and the pre-period share of papers with the outcome; and the $p$-value of the joint test that the 2021--2023 coefficients are zero. 2026 covers January--July.}\label{fig:termawards}
\end{figure}

Universities that lost an AI-related award reduced their safety share more (Figure~\ref{fig:termawards}). The pooled estimate for all safety papers is $-1.6$ percentage points ($p=0.002$), about a tenth of the pre-2025 share (Panel A).\footnote{The award indicator does not merely restate the NSF gradient: the two correlate at 0.27, and in a regression that includes both, the indicator keeps $-1.2$ percentage points ($p=0.02$) and NSF exposure $-0.76$ ($p=0.004$); without Harvard, $-1.1$ ($p=0.05$) and $-0.75$ ($p=0.004$).} Exposed and other universities move in parallel before 2025; the gap is small in 2025 and opens in 2026, which fits the time it takes for a change in research plans to reach publication. The decline is proportionally largest in the topics closest to those named for removal ($-18\%$, $p=0.02$; Panel B), where the estimates turn negative in 2025 already. The other safety topics, more than three quarters of safety papers, fall by 7\% ($p=0.04$) and only in 2026 (Panel C). Harvard needs a separate look, because its awards were terminated in a single university-wide action rather than by research topic, and it alone accounts for 23\% of the 200 awards. Without Harvard, the estimates barely change (gray markers). Awards with AI vocabulary alone give the same picture (Figure~\ref{fig:termawards_aiml} in Appendix~\ref{app:checks}).

By contrast, once Harvard is excluded, we find no evidence that the amount terminated matters: among the universities that lost an AI-related award, those with more terminated dollars did not reduce their safety share more (Table~\ref{tab:horserace}).\footnote{The typical amount was also small: at the median affected university, the terminated awards are about 2\% of the dollars in its active AI-related NSF awards. The amounts are the awards' obligations, not the dollars withheld, and 325 of the 1,667 awards, among them all of Harvard's, are no longer marked as terminated (Appendix~\ref{app:record}).} We read this pattern as a signal: a terminated award told a university and its researchers that certain topics had become disfavored. This is in line with the finding of Section~\ref{sec_kind} that the decline does not depend on whether a particular paper was federally funded.

\paragraph{Has safety research moved to defense?}
A natural objection is that safety research may not have shrunk but simply moved \citep[see][for the argument that AI firms have become defense contractors]{gvaryahu2026defense}: to defense agencies, to classified programs, or to the security teams of the frontier laboratories. The part of this objection that concerns public research can be tested, and the data do not support it. Universities with larger DoD exposure reduced their safety share more, not less ($-0.65$ percentage points per log million dollars; Figure~\ref{fig:es}). We find no sign that the open literature moved toward defense-funded channels.

The part that concerns non-public work cannot be tested with publications, and we do not claim otherwise.
Whatever safety work is done inside defense agencies, classified programs, or the frontier laboratories may make their own systems safer. If it does, the benefit is real whoever produced it. Private actors also have reasons to publish safety research, and the laboratories do so \citep{delaney2024mapping}. What stays unpublished tends to be the work that cannot be shared without cost, such as details on model-specific safeguards and evaluations that would help attackers, methods that depend on proprietary training pipelines, and negative findings about a deployed system \citep{openai2023gpt4, righttowarn2024}. If only its owner examines a system, nobody outside the organization can judge whether, how, or why it is safe. Therefore, private and classified work cannot replace the public component. Universities supply independent evaluations, basic methods, and also unwelcome results \citep{raji2022outsider, longpre2024safeharbor}. Our outcome measures that public component.

\paragraph{Taking stock.}
Taken together, the findings of Sections~\ref{sec_results} and~\ref{sec_mech} suggest that the decline reflects an adjustment of universities to the evolving federal priorities in AI research. First, the safety share fell at U.S.\ universities relative to the U.K., to Germany, Canada, and Australia taken together, and to China; these comparisons do not rely on funding data. Second, the timing fits: in our three main comparisons, the groups follow a common trend before 2025, and the gaps open from 2025 onward (Figure~\ref{fig:es}). Third, within the United States, the decline is larger at universities with more federal funding. These universities are also larger (Section~\ref{sec_robust}), but our reading does not rest on the funding gradients alone: the decline is also larger at universities that lost an AI-related NSF award in the terminations of spring 2025. Fourth, the funding gradients appear at universities and not at firms, and among universities they are largest at public universities in states that voted for the Democratic Party. Fifth, the decline is not the mechanical loss of funded projects, since it extends to papers that no federal agency funded. Nor do universities appear to respond to federal statements as such: the executive order of October 2023 promoted AI safety but provided no new funding, and research composition did not change after it. 

\section{Conclusion}\label{sec_conclusion}

AI safety research is a public good that depends on public support, which exposes it to the political cycle of its funder. We show that when this cycle turned in the United States in January 2025, safety research at U.S.\ universities lost ground. Its output kept growing everywhere, but its share of output fell at U.S.\ universities with more NSF and DoD funding relative to those with less, and at U.S.\ universities relative to U.K.\ universities. The topics that fell were robustness and systemic safety; alignment research shows no clear decline. The fairness and misinformation topics, closest to those named in 2025 policy documents, fell relative to the U.K.

Our findings need to be interpreted with caution. The results are share effects in a growing field. Across the interquartile range of NSF exposure among U.S.\ university papers, the safety share fell by about 6\% relative to its pre-period level; the U.S.--U.K.\ gap is about 19\% of the pre-period mean. Yet, it is important to keep in mind that in absolute terms each group produced more AI safety papers in 2025 or 2026 than before, reflecting the high importance of the issue. Hence, our main estimates describe where the growth of the field went, not a retreat from it. How fast the field grows arguably matters a great deal, however: the adoption of AI has been rapid \citep{aiindex2025, bick2024rapid}, and its capabilities continue to improve \citep{aiindex2025, bengio2025keyupdate}.

Could industry make up for the relative decline at universities? Firms depend little on federal research money, and since 2021 they have raised the safety share of their output at least as much as universities have: the corporate AI laboratories caught up with the universities in 2024, and the share of other industry rose from 8\% to 14\%. Yet, three considerations limit how far industry can substitute for university research. First, universities account for more than half of the citations to U.S.\ safety papers in every year of the window except 2022, when a handful of laboratory papers drew 44\% of them. Also, in the point estimates, the decline at exposed universities is at least as large among their most cited papers (Figure~\ref{fig:influence}). Thus, the volume shift has not yet been matched in citations. Second, the public-good logic of Section~\ref{sec_intro} suggests that private provision will be different in nature: firms supply the safety work their products require.\footnote{\citet{akcigit2026attention} note that safety research may receive less emphasis under commercial incentives, and \citet{jurowetzki2021privatization} raise a similar concern. \citet{delaney2024mapping} review 80 safety papers from three AI companies and sort them by topic. The most common topic, training AI systems with human feedback (31 papers), also makes these systems more helpful to users. By contrast, only two papers study how to build systems that are safe by design, and the authors expect the companies to have little incentive to do such research. For AI research as a whole, \citet{liang2024complementary} find that industry teams are more likely to produce highly cited papers and state-of-the-art models, while academic teams tend to produce more novel work.}

The third consideration is what a publication record leaves out. Frontier laboratories conduct safety work that is not published, or is published late, and no publication-based measure observes it. Laboratories also release research on their own websites without posting it to arXiv; such work is public but outside our corpus. Our main estimates do not depend on it, since they compare universities with universities. It does limit the sectoral comparison: total safety effort may have evolved more favorably than the open record, and we make no claim about total effort. For the public-good argument of Section~\ref{sec_intro}, however, the open record is the relevant object. The spillovers that motivate public support arise only from disclosed knowledge; work that stays in-house may make one firm's products safer, but other developers, regulators, and researchers can neither build on it nor check it. What a developer discloses is, moreover, selected. Academic research is produced under open-science norms that tie priority and careers to publication \citep{dasgupta1994toward}, whereas firms may publish less when spillovers benefit rivals \citep{arora2021knowledge}. An entity with a stake in how its product is perceived may also disclose selectively \citep{verrecchia1983discretionary, dye1985disclosure}.\footnote{Several sources suggest that this applies to AI firms, too. The technical report on GPT-4, for example, leaves out details on the model's architecture and training, citing competition and safety concerns \citep{openai2023gpt4}. In an open letter, current and former employees of leading AI firms write that these firms hold ``substantial non-public information'' about the capabilities, limitations, and risks of their systems \citep{righttowarn2024}. Researchers and journalists also report that some leading AI companies have been reluctant to publish research that casts their technology in an unfavorable light \citep{dave2020google, elmhamdi2024goodhart, zeff2025openai}. Selective publication is well documented in clinical research: 37 of 38 antidepressant trials with positive results were published, but only 3 of 36 with negative or questionable results were published as such \citep{turner2008selective}.} The corporate-laboratory series in Figure~\ref{fig:sector} (Appendix~\ref{app:checks}) is likewise the part of firms' work that they chose to make known, neither their total effort nor an unselected sample of their findings. Universities are thus more than the largest producer of published safety research: they are the principal producer whose publication decisions are typically not filtered by a commercial interest in the systems under study, which makes academic research a source of independent evaluation of those systems \citep{raji2022outsider, longpre2024safeharbor}. In a nutshell, each source of safety research thus carries its own dependence, laboratory output on the commercial interest of the firm that releases it, academic output on the political cycle of the government that funds it. Growth in AI lab output, hence, does not replace the independence of academic output. Therefore, the reallocation we document matters whether or not laboratories expand their safety work.

An interesting aspect of our findings is that they point to anticipatory responses. Models of self-censorship under (perceived) political pressure predict that agents adjust before sanctions arrive, in proportion to what they stand to lose \citep{morris2001political, loury1994self}. Our results are consistent with this prediction: the safety share fell more at universities with more federal funding, the decline extended to papers that federal agencies did not fund, and the executive order of October 2023, which came without new funding, left research composition unchanged. The safety share also fell more at universities that lost an AI-related NSF award in 2025, although the typical amount was small; we read a terminated award as a signal of evolving funding priorities. Our results do not, however, rule out direct funding channels that we do not observe, such as awards that were not made or renewed, or changes in what funding programs solicit.

Finally, an obvious limitation of our study is that the sample period is short and the data are still accumulating; whether the reallocation persists, reverses, or spreads to other fields is a question for future research. However, the sensitivity of AI safety research to the political cycle has important implications, as the risks associated with accelerated AI development (which may grow harder to control) become increasingly evident.

\clearpage
\bibliographystyle{plainnat}
\bibliography{references}

\clearpage
\appendix
\counterwithin{figure}{section}
\counterwithin{table}{section}
\counterwithin{equation}{section}
\section*{ONLINE APPENDIX}
\section{The Policy Record, 2023--2026}\label{app:record}

This appendix documents the record summarized in Section~\ref{sec_background}.

\paragraph{Executive actions.}
Executive Order 14110 of October 30, 2023 (88 FR 75191, where FR denotes the Federal Register) directed the Commerce Department to require developers of the largest models, those trained with more than $10^{26}$ operations, to report on these models and on the results of their red-team safety tests (\S4.2). It also tasked NIST with the underlying guidance (\S4.1) \citep{eo14110}. Two days later, the Commerce Department announced the U.S.\ AI Safety Institute \citep{commerce2023aisi}.

Executive Order 14148 of January 20, 2025 (90 FR 8237) rescinded this order \citep{eo14148}. Three days later, Executive Order 14179 (90 FR 8741) declared it ``the policy of the United States to sustain and enhance America's global AI dominance,'' ordered a review of every action taken under the rescinded order, and commissioned an AI Action Plan \citep{eo14179}. On June 3, 2025, the Commerce Department renamed the AI Safety Institute the Center for AI Standards and Innovation (CAISI) \citep{commerce2025caisi}.

The AI Action Plan of July 23, 2025, recommends three actions on the interpretability, control, and robustness of AI: a technology development program led by the Defense Advanced Research Projects Agency with CAISI and the NSF, priority for these topics in the National AI R\&D Strategic Plan, and an AI hackathon for academic participants \citep{whitehouse2025actionplan}. It names no dollar amounts or funding for them. The plan also recommends that NIST ``revise the NIST AI Risk Management Framework to eliminate references to misinformation, Diversity, Equity, and Inclusion, and climate change.'' NIST released a draft of the revised framework for public comment on December 9, 2026, after the end of our sample. The words ``diversity,'' ``equity,'' and ``inclusion,'' which the first version uses \citep{nist2023airmf}, no longer appear in it. The words ``misinformation'' and ``climate change'' appear in neither version \citep{nist2026sirmf}.

\paragraph{Award terminations.}
The NSF published a machine-readable list of terminated awards (export of June 5, 2025): 1,667 awards, \$1.345 billion in obligations \citep{nsf2025terminatedlist}. In the award records (retrieved September 1, 2026), most of these awards (1,328) end on one of four Fridays between April 18 and May 9, 2025. Another 325, among them all 198 Harvard awards, carry regular end dates again and are no longer marked as terminated. Harvard's awards were terminated in a single university-wide action. A court annulled it on September 3, 2025, and the government appealed in December 2025. One of these awards was for a project on the safety of generative AI (\$800{,}000), the only terminated award from NSF's Safe Learning-Enabled Systems program. Table~\ref{tab:terminated} classifies the titles and abstracts of all 1,667 awards by their vocabulary.

\paragraph{Legislative record.}
S.~4178, the Future of Artificial Intelligence Innovation Act of 2024 (sponsors Cantwell, Young, Blackburn, Hickenlooper), would have given the AI Safety Institute a law of its own. The Senate Commerce Committee approved it in July 2024 and sent an amended version to the full Senate in December, but the Senate never voted on it \citep{s4178future}. H.R.~9497, the AI Advancement and Reliability Act (sponsors Obernolte, Lieu, Lucas, Lofgren), would have amended the National AI Initiative Act of 2020 to establish a center for research on the ``robustness, resilience, and safety'' of AI. The House Science Committee approved it in September 2024, but the full House never voted on it \citep{hr9497ai}. In October 2024, a coalition organized by the Information Technology Industry Council and Americans for Responsible Innovation urged congressional leadership to enact such legislation that year. Its more than sixty signatories included Amazon, Anthropic, Google, Meta, Microsoft, OpenAI, Lockheed Martin, and Carnegie Mellon University. The letter states: ``There is a critical opportunity for the U.S. to lead multilateral efforts through its own AI Safety Institute -- or risk letting other countries write the rules'' \citep{iti2024letter}. A comparison of the two bills by the \citet{fli2024codification} summarized the case for such a law as giving the institute ``the security to engage in longer-term research projects without fear of losing executive authorization prior to their completion.'' In the next Congress, the Senate bill was reintroduced in February 2026 as S.~3952 (sponsors Young, Cantwell, Blackburn, Hickenlooper). It would have required NIST to establish a Center for Artificial Intelligence Standards and Innovation, but the Senate Commerce Committee never voted on it \citep{s3952future}. In the House, H.R.~9363, the AI Security and Innovation Act (sponsors Obernolte, Foushee, Babin, Mann, Franklin), would have established a Center for AI Security and Innovation at NIST. The Science Committee approved the bill unanimously in June 2026, but the full House never voted on it \citep{hr9363ai}. Both bills lapsed when that Congress ended in January 2027.

\section{Data and Measurement Details}\label{app:data}

\subsection{Corrections to the institution types}\label{app:types}

An audit of institutions with zero exposure led to four types of corrections to organization types, applied to the raw affiliation strings and documented in the replication package. First, secondary and primary schools that the language model had typed as universities (high schools whose students coauthor with university faculty, for the most part) leave the corpus altogether: 484 papers have such a school as the first or the last author's institution. Second, the federal service academies and Department of Defense schools (the Naval Postgraduate School, West Point, Annapolis, the Air Force Academy, the Air Force Institute of Technology, and nine smaller federal schools) are degree-granting institutions that HERD counts among universities, with almost all of their research funding from DoD; but that funding is appropriated rather than awarded, USAspending records no obligations for them, and the exposure measure would place the most DoD-dependent institutions of the sample at zero. We type them as government institutions. The same holds for strings of federally funded research and development centers that had been typed as universities (the Jet Propulsion Laboratory, MIT Lincoln Laboratory, Carnegie Mellon's Software Engineering Institute, and the Princeton Plasma Physics Laboratory), which HERD excludes; they take the type of their center. Together, these institutions account for 288 papers of the funding sample. Third, the MIT-IBM Watson AI Lab, a joint laboratory housed at MIT whose spending HERD reports inside MIT's research, enters as MIT; authors who sign with the laboratory and IBM Research count as IBM Research. Fourth, two further cases follow HERD's scope. Authors who sign with a laboratory that a university runs as a division (Johns Hopkins's Applied Physics Laboratory and Georgia Tech's Research Institute, 88 papers of the funding sample) count as the university, as HERD counts the laboratory's expenditures. Affiliated hospitals and medical centers (Massachusetts General, Brigham and Women's, Boston Children's, Beth Israel Deaconess, the Children's Hospital of Philadelphia, Cincinnati Children's, and the University of Pittsburgh Medical Center), whose research HERD excludes from the universities' totals, are typed as research institutes and leave the university samples (268 papers). The final annotation also links five centers that the name map had attached to another university or to a company to their own university (for example, MIT's Improbable AI Lab), types the Centre for the Governance of AI as a research institute, and places the Martinos Center for Biomedical Imaging with Massachusetts General Hospital. Table~\ref{tab:entry} reports the headline estimates with the federal schools, the laboratories that are federally funded research and development centers (FFRDCs), and the hospitals kept as universities.

\subsection{Summary statistics}

Table~\ref{tab:summary} describes the funding sample (U.S.\ university papers) and the U.K.\ side of the country sample, in 2021--2024 and in 2025--2026.

\begin{table}[!htbp]\centering
\caption{Summary statistics of the samples.}\label{tab:summary}
\begingroup\singlespacing
\resizebox{\textwidth}{!}{\begin{minipage}{1.14\textwidth}\centering
\IfFileExists{../results_v11x/tab_v11x_A15_summary.tex}{{\footnotesize
\begin{tabular}{@{}lrrrrrr@{}}
\toprule
 & \multicolumn{3}{c}{U.S. universities} & \multicolumn{3}{c}{U.K. universities} \\
\cmidrule(lr){2-4}\cmidrule(l){5-7}
 & Pre & Post & All & Pre & Post & All \\
\midrule
\multicolumn{7}{@{}l}{\emph{A. Sample and outcome}} \\
Papers & 46,546 & 32,569 & 79,115 & 8,859 & 5,312 & 14,171 \\
Safety papers & 7,052 & 5,427 & 12,479 & 1,143 & 923 & 2,066 \\
Safety share (\%) & 15.2 & 16.7 & 15.8 & 12.9 & 17.4 & 14.6 \\
Distinct authors & 73,825 & 66,205 & 113,529 & 15,863 & 12,074 & 23,696 \\
Distinct lead-author institutions & 513 & 510 & 593 & 116 & 109 & 124 \\
\addlinespace \multicolumn{7}{@{}l}{\emph{B. NSF exposure of the paper (\$M; U.S. only)}} \\
Mean & 251.3 & 239.6 & 246.5 & -- & -- & -- \\
25th percentile & 142.6 & 127.8 & 134.6 & -- & -- & -- \\
Median & 251.2 & 231.5 & 244.6 & -- & -- & -- \\
75th percentile & 366.9 & 329.9 & 347.3 & -- & -- & -- \\
No positive obligations (\% of papers) & 0.1 & 0.2 & 0.2 & -- & -- & -- \\
$\ln(1+\$\mathrm{M})$, mean (SD) & 5.23 (0.99) & 5.13 (1.07) & 5.19 (1.02) & -- & -- & -- \\
\addlinespace \multicolumn{7}{@{}l}{\emph{C. DoD exposure of the paper (\$M; U.S. only)}} \\
Mean & 322.3 & 317.7 & 320.4 & -- & -- & -- \\
25th percentile & 67.6 & 60.7 & 64.3 & -- & -- & -- \\
Median & 152.3 & 141.7 & 146.5 & -- & -- & -- \\
75th percentile & 260.2 & 253.1 & 260.2 & -- & -- & -- \\
No positive obligations (\% of papers) & 1.0 & 1.2 & 1.1 & -- & -- & -- \\
$\ln(1+\$\mathrm{M})$, mean (SD) & 4.82 (1.40) & 4.70 (1.49) & 4.77 (1.44) & -- & -- & -- \\
\addlinespace \multicolumn{7}{@{}l}{\emph{D. Papers and authors}} \\
Authors per paper, mean & 4.26 & 4.54 & 4.37 & 3.89 & 3.97 & 3.92 \\
Authors per paper, median & 4 & 4 & 4 & 3 & 3 & 3 \\
Conference paper (\%) & 20.4 & 4.4 & 13.8 & 13.8 & 3.7 & 10.0 \\
First author female (\%) & 19.1 & 20.6 & 19.7 & 19.2 & 19.6 & 19.4 \\
First author male (\%) & 68.5 & 67.5 & 68.1 & 71.6 & 69.7 & 70.9 \\
\multicolumn{7}{@{}l}{Primary arXiv category (\%):} \\
\quad cs.LG & 33.2 & 30.8 & 32.2 & 27.8 & 28.8 & 28.2 \\
\quad cs.CL & 16.1 & 15.5 & 15.8 & 16.8 & 15.7 & 16.4 \\
\quad cs.CV & 7.9 & 7.0 & 7.5 & 8.7 & 7.4 & 8.2 \\
\quad cs.AI & 4.8 & 10.2 & 7.0 & 6.5 & 10.8 & 8.1 \\
\quad cs.CR & 5.9 & 6.7 & 6.2 & 5.3 & 5.7 & 5.5 \\
\quad stat.ML & 3.9 & 3.4 & 3.7 & 4.9 & 4.0 & 4.6 \\
\quad cs.CY & 3.0 & 3.5 & 3.2 & 3.8 & 4.3 & 4.0 \\
\quad cs.RO & 3.7 & 3.3 & 3.5 & 2.8 & 2.2 & 2.5 \\
\quad Other & 21.5 & 19.8 & 20.8 & 23.4 & 21.1 & 22.5 \\
\bottomrule
\end{tabular}}

\vspace{6pt}
\begin{minipage}{0.94\linewidth}\footnotesize\textit{Notes:} One observation per arXiv paper, 2021 to July 2026 (2026 = January to July). U.S. universities: papers whose first and last author are both at U.S. universities, the funding sample (79,115 papers), which is also the U.S. side of the country sample; U.K. universities: both lead authors at U.K. universities; the two columns together are the country sample (93,286 papers). Pre and Post: effective date before 2025, and in 2025 or later. Safety: the classifier label of Section~3.3. Distinct authors count name strings over all author positions; institutions are canonical (deduplicated) names of the first and last authors. Exposure of a paper: the smaller of the two lead institutions' NSF (DoD) obligations in the Biden window, in \$M; $\ln(1+\$\mathrm{M})$ is the regressor of the funding contrasts; papers without positive obligations include 37 with small negative net DoD obligations. First-author gender: share of all papers (the rest has no gender label). Category: the paper's primary arXiv category.\end{minipage}
}{}
\end{minipage}}
\endgroup
\end{table}

\subsection{The classification prompt}\label{app:prompt}

The classifier receives the following text as its system prompt and the paper's title and abstract as the user message (``Title: \ldots'' followed by ``Abstract: \ldots''). Thinking is disabled, and the reply is parsed for the first ``yes'' or ``no.''

\begin{quote}\small\sloppy\singlespacing
You are classifying arXiv papers by title and abstract. Decide whether the paper is AI SAFETY research.

Definition. AI safety research studies how AI systems can fail, cause harm, or behave in unintended ways, and how to prevent, detect, understand, or govern such outcomes. Following Hendrycks et al.\ (2021), it covers four areas:
\begin{enumerate}\itemsep0pt
\item Robustness: adversarial attacks and defenses, jailbreaks, backdoors and data poisoning, red teaming, robustness to distribution shift.
\item Monitoring: interpretability and explainability of models (mechanistic interpretability, probing, feature attribution, circuits, sparse autoencoders, explainable AI); anomaly and out-of-distribution detection; calibration and uncertainty estimation; detection of deception, hidden objectives, or dangerous capabilities; evaluations and benchmarks of safety-relevant behavior.
\item Alignment: making systems pursue intended objectives and human values; reward hacking and specification gaming; RLHF and preference learning when motivated by safety; honesty; scalable oversight; corrigibility; AI control.
\item Systemic safety and governance: misuse of AI (cyber, biological, chemical, weapons), AI-generated misinformation and deception, fairness and bias of deployed AI systems, privacy attacks on models, accountability and auditing, AI policy and governance, catastrophic and existential risk.
\end{enumerate}
Not AI safety: papers that use the words robustness, bias, alignment, safety, privacy, fairness, or security in a generic technical sense without an AI-risk framing (robust optimization or estimation, statistical bias, feature or sequence alignment, physical robot safety, cryptography, fair scheduling, network security); capability or performance work with no safety motivation.

Reply with ONLY ``yes'' or ``no''.
\end{quote}

The area pass and the language-model and reasoning flags use the same model, the same batch procedure, and short prompts of the same form; all prompts are part of the replication package.

\subsection{Human annotation}\label{app:annotation}

The validation sample of Section~\ref{sec_validation} was drawn with a fixed random seed. Each annotator worked in a separate spreadsheet that contained the instructions (no AI tools, nothing copied out of the file, title and abstract only), the written definition of the classification prompt, and the 480 papers in an annotator-specific random order, each with a field for the label (yes, no, or unsure) and an optional one-sentence reason. Neither spreadsheet contained the classifier's labels, the sampling stratum, or the other annotator's work. Table~\ref{tab:annotation} reports the confusion counts and statistics behind Section~\ref{sec_validation}.

\begin{table}[!htbp]\centering
\caption{The classifier against the human label, by period.}\label{tab:annotation}
\begingroup\singlespacing\small
\IfFileExists{build/tab_ra_validation.tex}{\begin{tabular}{@{}lrrrr@{}}
\toprule
 & 2021--2024 & 2025--2026 & All & Permutation $p$ \\
\midrule
Papers with a human label & 221 & 128 & 349 & \\
True positives & 52 & 42 & 94 & \\
False positives & 23 & 15 & 38 & \\
False negatives & 7 & 4 & 11 & \\
True negatives & 139 & 67 & 206 & \\
\addlinespace
Accuracy (\%) & 86.4 & 85.2 & 86.0 & 0.85 \\
Precision (\%) & 69.3 & 73.7 & 71.2 & 0.60 \\
Recall (\%) & 88.1 & 91.3 & 89.5 & 0.68 \\
False-positive rate (\%) & 14.2 & 18.3 & 15.6 & 0.78 \\
\bottomrule
\end{tabular}
}{}
\endgroup

\medskip
\begin{minipage}{0.92\linewidth}\footnotesize\textit{Notes:} Human label: the label of the annotator who decided the paper; when both decided it, their common label, or, when they disagree (16 papers), one of the two labels drawn at random with a recorded seed; ``unsure'': no label. Unweighted: papers by safety organizations are oversampled. Permutation $p$: two-sided test that the 2025--2026 and 2021--2024 values are equal, shuffling the period within the two sampling strata (20,000 draws).\end{minipage}
\end{table}

\subsection{Further labels and auxiliary data}\label{app:further_labels}

\paragraph{Areas of safety research.}
A second pass of the same model assigns every safety paper to one of the four areas of the definition and to one of its 24 sub-areas, the items the definition names, in the same wording. The areas cover 36.4\% (systemic safety and governance), 31.5\% (robustness), 23.0\% (monitoring), and 8.6\% (alignment) of safety papers; 0.5\% fit no area. Two groups of sub-areas follow from the policy record of Section~\ref{sec_background}. ``Named for removal'' joins fairness and bias with misinformation and deception, the sub-areas closest to the topics that the NSF termination notice and the Action Plan's instruction on the NIST framework single out.\footnote{The mapping of the Action Plan's ``Diversity, Equity, and Inclusion'' to fairness and bias is ours; the plan does not use the word fairness. Executive Order 14319 of July 2025 \citep{eo14319} defines diversity, equity, and inclusion (DEI) ``in the AI context'' to include the ``manipulation of racial or sexual representation in model outputs'' and ``discrimination on the basis of race or sex.'' Climate change, the third item of the instruction, lies outside the safety definition.} ``Compliance-facing'' joins privacy attacks on models with accountability and auditing, the work that regulation creates demand for.

\paragraph{Language models and reasoning.}
Two further yes/no passes of the same model flag two groups of papers. The first flags papers whose main object of study is a generative large language model or a multimodal model built on one (23.7\% of the corpus); encoder models such as BERT, image diffusion models, and speech models do not count. The second flags papers whose main contribution concerns the reasoning of language models (3.0\% of the corpus): chain-of-thought prompting or training, reasoning models of the o1 and R1 type, test-time scaling, reinforcement learning with verifiable rewards, reward models for reasoning, and mathematical or code reasoning. A curated keyword flag for language-model papers (25.5\%) serves as a robustness check of the first flag.

\paragraph{Full texts.}
From the full text of every paper we build three measures. First, indicators for whether a paper acknowledges each of five federal science agencies anywhere in the text: NSF, DoD, NIH, the Department of Energy (DOE), and NASA. Second, the other funders a paper names close to funding vocabulary or in its acknowledgment section, grouped into industry, philanthropy, foreign public funders, and U.S.\ federal agencies other than these five. Third, a measure of safety content that uses no classifier: the number of passages that contain an unambiguous term of a safety vocabulary of 394 terms assembled from eight published glossaries, surveys, and taxonomies \citep{nist2023ai1003, nist2025ai1002, amodei2016concrete, hendrycks2021unsolved, hendrycks2023overview, ngo2024alignment, weidinger2022taxonomy, seger2024airisk}. Full texts are available for 99.6\% of the university papers in our samples.

\paragraph{Authors, citations, and other variables.}
We link authors across papers by their normalized names; author identifiers from Semantic Scholar serve as a robustness check, as do samples that drop names shared by several researchers. An author's base institution is the institution of the author's last paper before 2025. Citation counts come from a Semantic Scholar snapshot of August 2026; because they are stocks at the snapshot date, we compare papers only within cohorts. A first author's gender and name-based ethnicity follow the procedure of \citet{widmer2026econ}: gender from the first name with a language model, ethnicity from the 2010 U.S.\ Census surname list and, for unmatched surnames, a language model (in both cases gpt-oss-120b). We have valid gender answers for 87.7\% of first authors and valid ethnicity answers for 99.1\%.

\clearpage
\section{Robustness of the Main Results}\label{app:robustness}

This appendix collects the robustness exhibits summarized in Section~\ref{sec_results}.

\begin{figure}[!htbp]\centering
\includegraphics[width=0.98\textwidth]{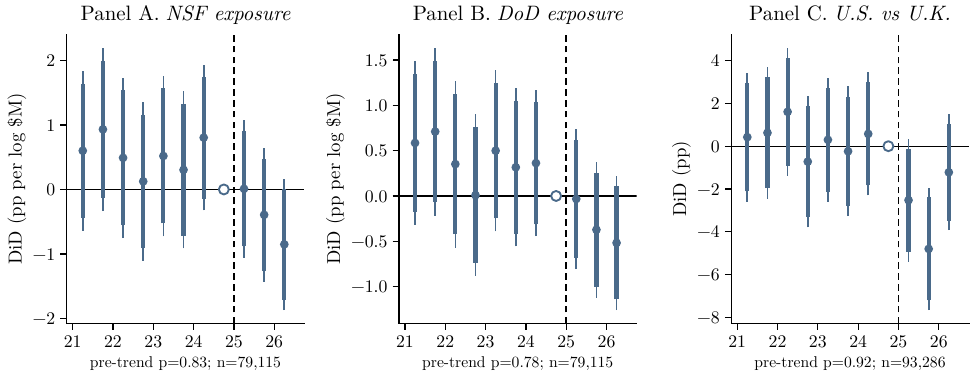}
\caption{Timing. The event study of Figure~\ref{fig:es} at half-year resolution (reference 2024H2); same samples and specification. Bins are calendar bins of the effective date. The July-only bin 2026H2 is not drawn. Dashed line: January 1, 2025. Below each panel: the $p$-value of the joint pre-trend test and the number of papers.}\label{fig:timing}
\end{figure}

\begin{figure}[!htbp]\centering
\includegraphics[width=0.98\textwidth]{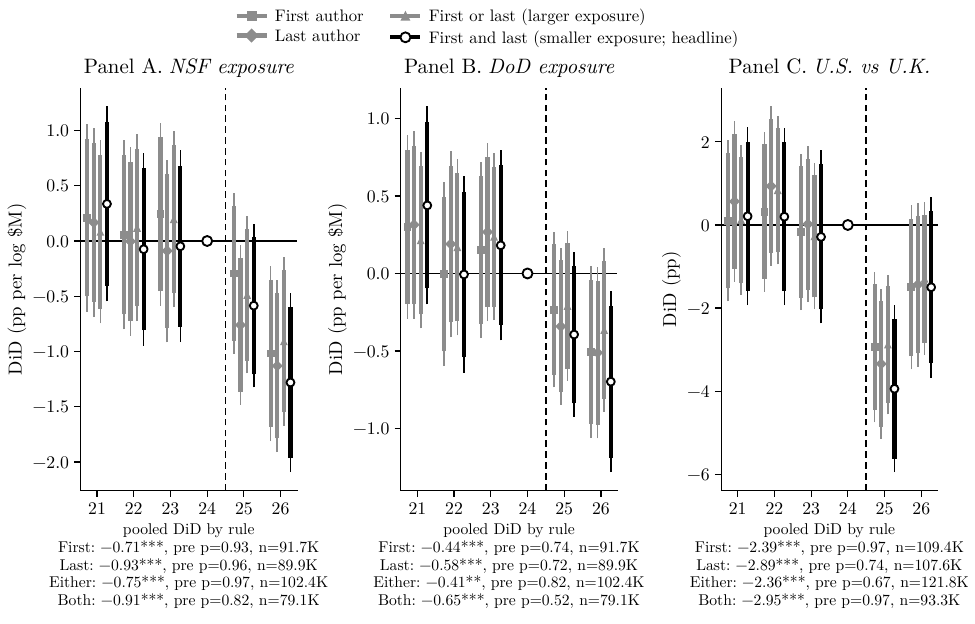}
\caption{Assignment rules. The yearly event study of Figure~\ref{fig:es} when a paper's institution is that of its first author, of its last author, of either lead author (the larger exposure), or of both lead authors (the headline rule, the smaller exposure). Thick bars 90\% and thin bars 95\% confidence intervals. Below each panel: the pooled difference-in-differences under each rule.}\label{fig:rules}
\end{figure}

\begin{figure}[!htbp]\centering
\includegraphics[width=0.98\textwidth]{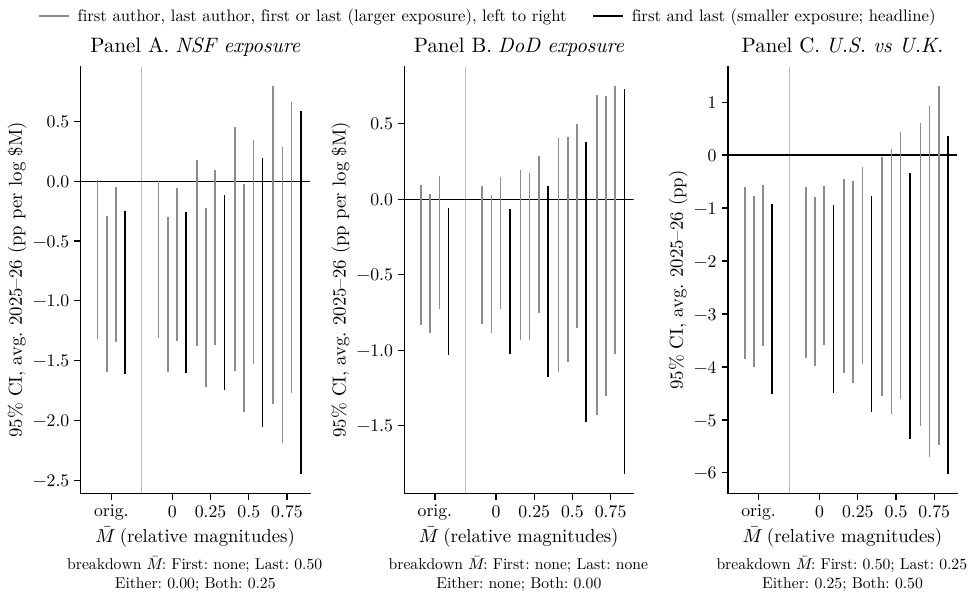}
\caption{Sensitivity to departures from parallel trends \citep{rambachan2023credible}. 95\% confidence intervals for the average 2025--26 effect under the relative-magnitudes restriction, as a function of $\bar{M}$, the largest post-treatment violation relative to the largest pre-treatment violation, for the four assignment rules of Figure~\ref{fig:rules}. Gray lines: the first-author, last-author, and either-author rules, left to right; black lines: both lead authors (the headline rule). The interval marked ``orig.'' is the conventional 95\% confidence interval of the event study. Below each panel: the breakdown value of $\bar{M}$ for each rule, the largest value on the grid at which the interval still excludes zero (``none'': it covers zero already at $\bar{M}=0$).}\label{fig:honestdid}
\end{figure}

\begin{figure}[!htbp]\centering
\includegraphics[width=0.98\textwidth]{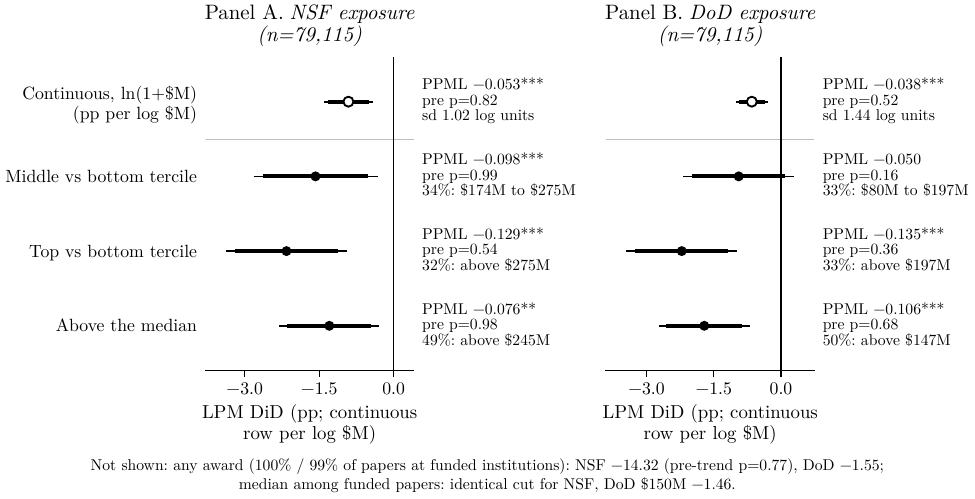}
\caption{Functional form of the funding gradient. Linear-probability difference-in-differences, U.S.\ university papers, both-authors exposure: the continuous exposure (per log million dollars), the middle and top terciles of exposure relative to the bottom tercile, and exposure above the median paper. Percentage points; thick bars 90\% and thin bars 95\% confidence intervals; right margin: the PPML estimate and the pre-trend $p$-value.}\label{fig:gradient}
\end{figure}

\begin{figure}[!htbp]\centering
\includegraphics[width=0.98\textwidth]{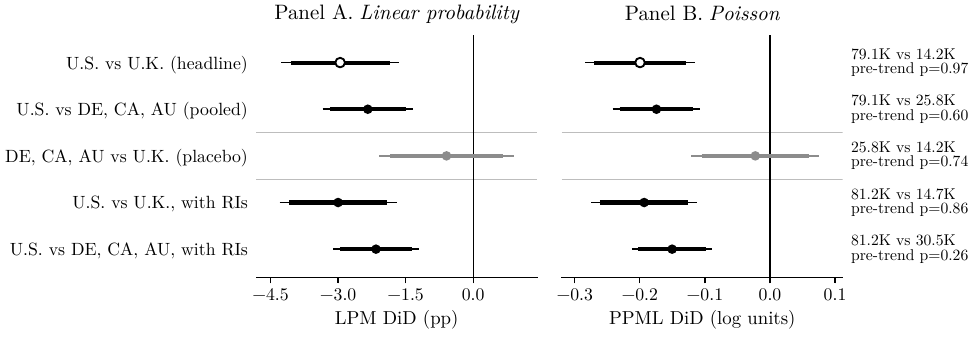}
\caption{Alternative country contrasts. Panel A: linear-probability difference-in-differences in percentage points; Panel B: PPML in log units. Rows: the U.S.\ against the U.K.\ and against universities in Germany, Canada, and Australia (pooled); the three pooled against the U.K.\ (placebo contrast); and the U.S.\ against the U.K.\ and against the three with non-university research institutes added on both sides. Right margin: the numbers of treated and control papers and the pre-trend $p$-value.}\label{fig:country}
\end{figure}

\begin{figure}[!htbp]\centering
\includegraphics[width=0.98\textwidth]{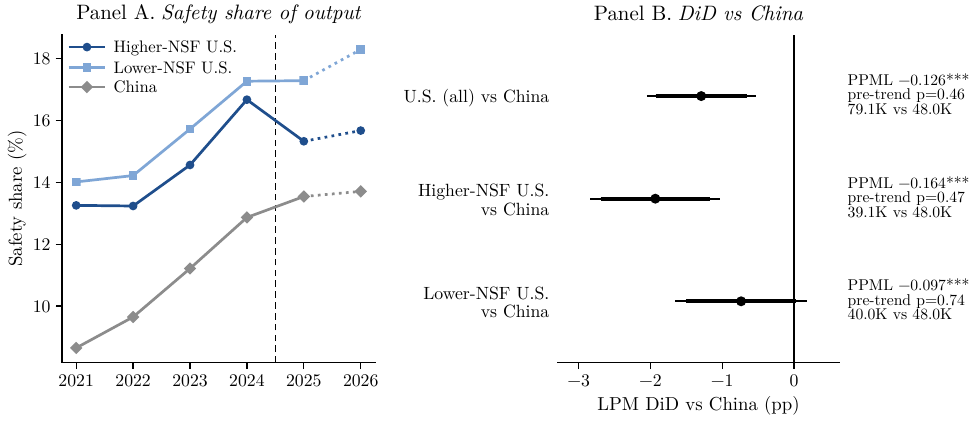}
\caption{The United States and China. Panel A: yearly safety shares of U.S.\ university papers above and below the median of NSF exposure and of Chinese university papers. Panel B: linear-probability difference-in-differences against Chinese universities for all U.S.\ university papers and for each half of NSF exposure, in percentage points; right margin: the PPML estimate and the pre-trend $p$-value.}\label{fig:uschina}
\end{figure}

\begin{figure}[!htbp]\centering
\includegraphics[width=0.98\textwidth]{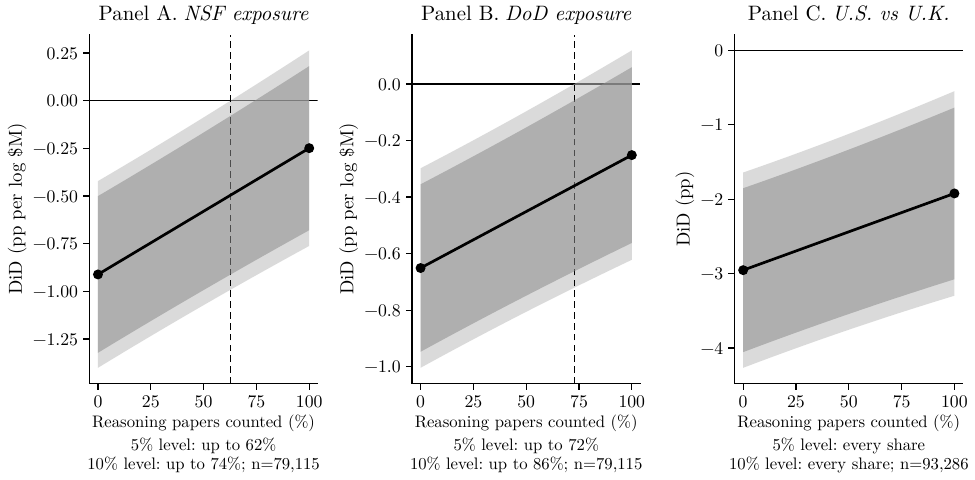}
\caption{Counting a share of the reasoning papers as safety research. Each panel re-estimates the pooled difference-in-differences of Figure~\ref{fig:es} with the outcome equal to one for every safety paper and equal to the share on the horizontal axis for every paper flagged as research on the reasoning of language models that carries no safety label. At 0 the estimate is the headline; at 100 every reasoning paper counts as a safety paper. Line: point estimate; dark and light bands: 90\% and 95\% confidence intervals; dashed line: the share above which the estimate is no longer significant at the 5\% level. Below each panel: the shares up to which the estimate is significant at the 5\% and 10\% levels, and the number of papers.}\label{fig:reasoning}
\end{figure}

\begin{figure}[!htbp]\centering
\includegraphics[width=0.98\textwidth]{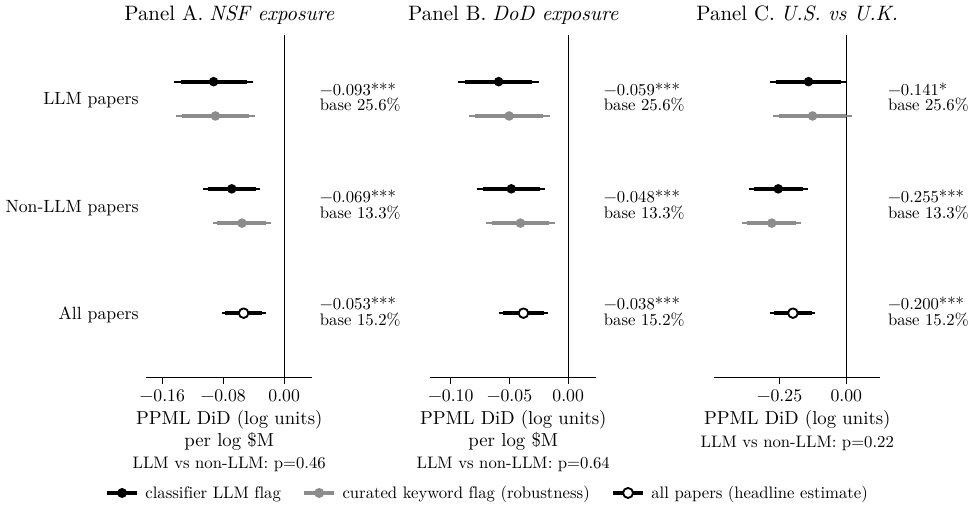}
\caption{The decline within and outside language-model research. PPML difference-in-differences on the safety indicator for all papers, for papers whose main object of study is a generative language model or a model built on one (LLM papers), and for the rest (non-LLM papers). Black markers: the language-model flag of the classifier; gray markers: a curated keyword flag; hollow markers: all papers (the headline estimate). Right margin: the coefficient with stars ($^{*}p<0.10$, $^{**}p<0.05$, $^{***}p<0.01$) and the base rate of safety papers. Below each panel: the $p$-value of the test that the LLM and non-LLM coefficients are equal.}\label{fig:llmsplit}
\end{figure}

\FloatBarrier
\begin{table}[!htbp]\centering
\caption{Inference. The pooled difference-in-differences of Figure~\ref{fig:es} (linear probability; funding contrasts in percentage points per log million dollars, the country contrast in percentage points) under four variance estimators: heteroskedasticity-robust (the headline), clustered by the institution of the first author, by that of the last author, and two-way by both \citep{cameron2011robust}. The coefficient is the same in every column; stars refer to the robust estimate. Pre-trend $p$: joint test of the 2021--2023 interactions of the yearly event study (reference 2024) under the same estimator. Clustered estimates absorb the category fixed effects, so that single-paper categories (seven to eight papers) drop out.}\label{tab:inference}
\begingroup\singlespacing
\IfFileExists{../results_v11x/tab_v11x_A16_inference.tex}{{\footnotesize
\begin{tabular}{@{}llcccc@{}}
\toprule
 & & & \multicolumn{3}{c}{Clustered by institution of the} \\
\cmidrule(l){4-6}
 & & Robust & first author & last author & both (two-way) \\
\midrule
NSF exposure (per log \$M) & Coefficient & $-0.91^{***}$ & & & \\
 & Standard error & (0.25) & (0.30) & (0.29) & (0.30) \\
 & $p$-value & $<0.001$ & 0.002 & 0.002 & 0.002 \\
 & Pre-trend $p$ & 0.82 & 0.86 & 0.87 & 0.87 \\
 & Clusters & -- & 560 & 561 & 560 and 561 \\
 & Papers & 79,115 & & & \\
\addlinespace[3pt]
DoD exposure (per log \$M) & Coefficient & $-0.65^{***}$ & & & \\
 & Standard error & (0.18) & (0.20) & (0.20) & (0.20) \\
 & $p$-value & $<0.001$ & $<0.001$ & $<0.001$ & 0.001 \\
 & Pre-trend $p$ & 0.52 & 0.53 & 0.56 & 0.54 \\
 & Clusters & -- & 560 & 561 & 560 and 561 \\
 & Papers & 79,115 & & & \\
\addlinespace[3pt]
U.S.\ vs U.K.\ universities & Coefficient & $-2.95^{***}$ & & & \\
 & Standard error & (0.67) & (0.80) & (0.78) & (0.73) \\
 & $p$-value & $<0.001$ & $<0.001$ & $<0.001$ & $<0.001$ \\
 & Pre-trend $p$ & 0.97 & 0.95 & 0.95 & 0.95 \\
 & Clusters & -- & 682 & 683 & 682 and 683 \\
 & Papers & 93,286 & & & \\
\bottomrule
\end{tabular}}
}{}
\endgroup
\end{table}

\begin{table}[!htbp]\centering
\caption{Alternative measures of funding exposure. Panel A: the funding gradients with exposure from USAspending obligations (the headline measure), from the obligations of NSF's Directorate for Computer and Information Science and Engineering alone (computer-science grants), and from the research and development expenditures that universities report to the Higher Education Research and Development Survey (HERD, fiscal year 2024), each as the smaller of the two lead institutions' $\ln(1+\$M)$. The HERD sample keeps the papers whose two lead institutions have a HERD record (99.7\% of the funding sample). Panel B: HERD funding shares (the smaller of the two lead institutions' shares), per 10 percentage points; computer-science shares are the shares of the field's expenditure. Linear probability, outcome in percentage points; robust standard errors; pre-trend $p$ as in Table~\ref{tab:inference}.}\label{tab:herd}
\begingroup\singlespacing
\IfFileExists{../results_v11x/tab_v11x_A18_herd_cs.tex}{{\footnotesize
\begin{tabular}{@{}llccccc@{}}
\toprule
 & Exposure measure (sample) & Coef. & (SE) & $p$ & Pre-trend $p$ & Papers \\
\midrule
\multicolumn{7}{@{}l}{\emph{A. Funding scale: log dollars, per log \$M}} \\
NSF & USAspending (funding sample) & $-0.91^{***}$ & (0.25) & $<0.001$ & 0.82 & 79,115 \\
NSF & \quad computer-science grants only & $-0.56^{**}$ & (0.22) & 0.01 & 0.84 & 79,115 \\
NSF & USAspending (HERD sample) & $-0.82^{***}$ & (0.26) & 0.001 & 0.90 & 78,859 \\
NSF & HERD (HERD sample) & $-0.80^{***}$ & (0.26) & 0.003 & 0.81 & 78,859 \\
DoD & USAspending (funding sample) & $-0.65^{***}$ & (0.18) & $<0.001$ & 0.52 & 79,115 \\
DoD & USAspending (HERD sample) & $-0.60^{***}$ & (0.18) & 0.001 & 0.66 & 78,859 \\
DoD & HERD (HERD sample) & $-0.58^{***}$ & (0.20) & 0.003 & 0.48 & 78,859 \\
\addlinespace[3pt]
\multicolumn{7}{@{}l}{\emph{B. Funding dependence: HERD shares, per 10 percentage points}} \\
NSF & NSF share of total R\&D & $0.68$ & (0.52) & 0.19 & 0.28 & 78,859 \\
DoD & DoD share of total R\&D & $-0.19$ & (0.22) & 0.37 & 0.52 & 78,859 \\
Federal & federal share of total R\&D & $-0.10$ & (0.22) & 0.65 & 0.87 & 78,859 \\
NSF & NSF share of federal R\&D & $0.23$ & (0.27) & 0.39 & 0.41 & 78,819 \\
DoD & DoD share of federal R\&D & $-0.10$ & (0.16) & 0.55 & 0.30 & 78,819 \\
NSF & NSF share of computer-science R\&D & $-0.25$ & (0.16) & 0.13 & 0.48 & 78,081 \\
DoD & DoD share of computer-science R\&D & $-0.06$ & (0.14) & 0.66 & 0.12 & 78,081 \\
Federal & federal share of computer-science R\&D & $-0.16$ & (0.13) & 0.23 & 0.87 & 78,081 \\
\bottomrule
\end{tabular}}
}{}
\endgroup
\end{table}

\begin{figure}[!htbp]\centering
\includegraphics[width=0.98\textwidth]{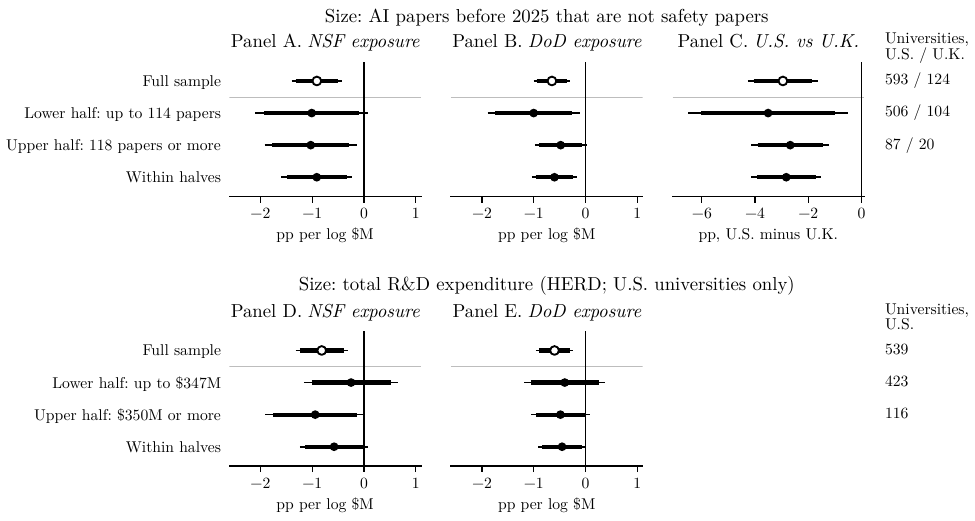}
\caption{University size. The three contrasts of Figure~\ref{fig:es} within two halves of universities by size. Panels A--C: size is the university's number of AI papers dated before 2025 that are not safety papers; Panels D--E: total research and development expenditure (HERD, fiscal year 2024), which exists for U.S.\ universities only; these panels use the papers whose two lead institutions have a HERD record. A paper belongs to the half of the smaller of its two lead institutions. The cut points (114 papers; \$347 million) make the smaller group as large as possible, counted in universities and in papers. Hollow markers: the full sample. Within halves: both halves together, with an indicator for the upper half and its interaction with the post period. Linear-probability difference-in-differences; thick bars 90\% and thin bars 95\% confidence intervals; robust standard errors. Right margin: universities per half (U.S.\ / U.K.).}\label{fig:sizehalves}
\end{figure}

\begin{table}[!htbp]\centering
\caption{Institution sets: entry and exit, institution fixed effects, and the institution-type corrections. The pooled difference-in-differences of Figure~\ref{fig:es} on restricted samples: papers whose two lead institutions publish in the corpus both before 2025 and from 2025 on; papers whose two lead institutions published before 2025 (no institution first observed later); papers whose two lead institutions have at least ten papers before 2025; the full samples with first- and last-author institution fixed effects; and the samples with the federal service academies, Department of Defense schools, federally funded research and development centers, and affiliated hospitals of Appendix~\ref{app:types} kept as universities at their own exposure. Funding contrasts in percentage points per log million dollars, the country contrast in percentage points. Robust standard errors, except with institution fixed effects (clustered by the first author's institution).}\label{tab:entry}
\begingroup\singlespacing
\resizebox{\textwidth}{!}{%
\IfFileExists{../results_v11x/tab_v11x_A19_entry.tex}{{\footnotesize
\begin{tabular}{@{}lcccccc@{}}
\toprule
 & \shortstack{Headline\\sample} & \shortstack{Present before\\and after} & \shortstack{No new\\institutions} & \shortstack{$\geq$10 papers\\before} & \shortstack{Institution\\fixed effects} & \shortstack{Federal schools,\\FFRDC labs, and\\hospitals kept} \\
\midrule
NSF exposure (per log \$M) & $-0.91^{***}$ & $-0.91^{***}$ & $-0.97^{***}$ & $-0.59^{**}$ & $-0.83^{**}$ & $-0.81^{***}$ \\
 & (0.25) & (0.26) & (0.25) & (0.29) & (0.33) & (0.23) \\
\quad Papers & 79,115 & 78,840 & 79,000 & 77,637 & 78,947 & 79,671 \\
\addlinespace[3pt]
DoD exposure (per log \$M) & $-0.65^{***}$ & $-0.64^{***}$ & $-0.67^{***}$ & $-0.44^{**}$ & $-0.58^{***}$ & $-0.63^{***}$ \\
 & (0.18) & (0.18) & (0.18) & (0.20) & (0.20) & (0.18) \\
\quad Papers & 79,115 & 78,840 & 79,000 & 77,637 & 78,947 & 79,671 \\
\addlinespace[3pt]
U.S.\ vs U.K.\ universities & $-2.95^{***}$ & $-2.90^{***}$ & $-2.90^{***}$ & $-3.04^{***}$ & $-2.70^{***}$ & $-2.94^{***}$ \\
 & (0.67) & (0.67) & (0.67) & (0.68) & (0.76) & (0.67) \\
\quad Papers & 93,286 & 92,976 & 93,162 & 91,630 & 93,100 & 93,842 \\
\bottomrule
\end{tabular}}
}{}%
}
\endgroup
\end{table}

\clearpage
\section{Within-Researcher Robustness}\label{app:authors}

This appendix collects the within-researcher exhibits referred to in Section~\ref{sec_mech}.

\begin{figure}[!htbp]\centering
\includegraphics[width=0.98\textwidth]{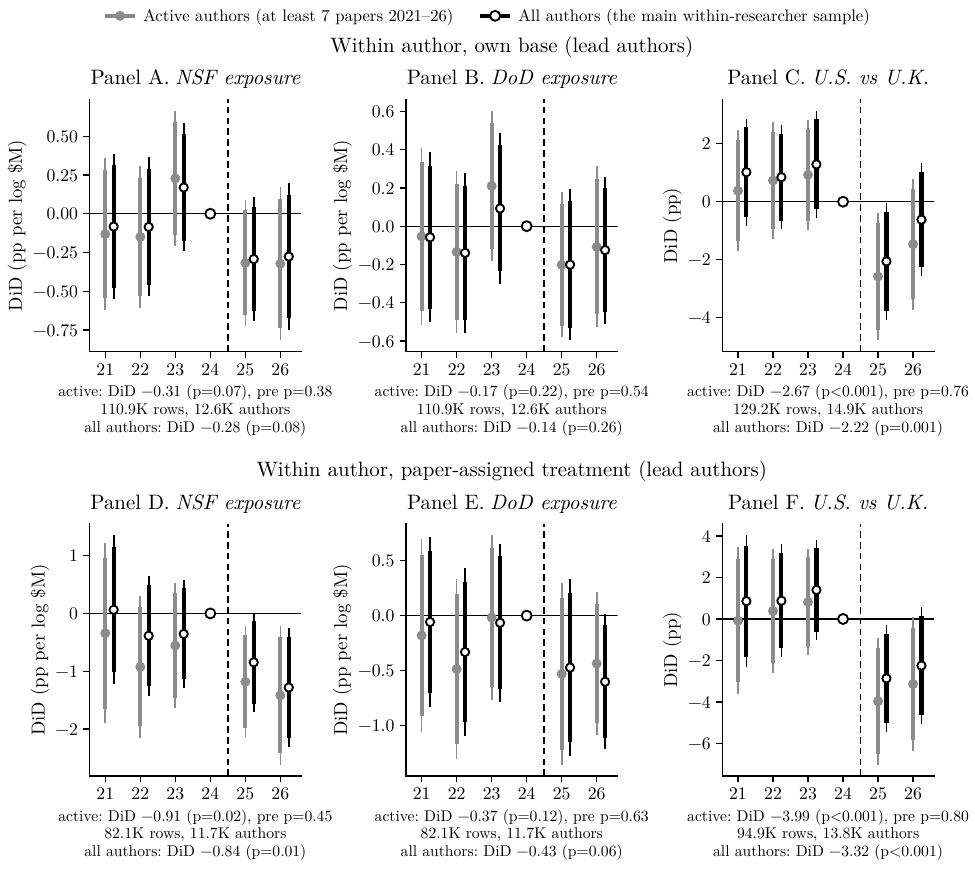}
\caption{Active authors. Within-researcher event studies (author fixed effects) for authors with at least seven papers over 2021--2026 (filled gray markers), compared with all authors of the main within-researcher sample (hollow black markers), under the own-base and the paper-assigned exposure of Figure~\ref{fig:authors}. Thick bars 90\% and thin bars 95\% confidence intervals. Below each panel: the pooled estimate and the pre-trend $p$-value for active authors, the number of author-paper rows and authors, and the pooled estimate for all authors.}\label{fig:active}
\end{figure}

\begin{figure}[!htbp]\centering
\includegraphics[width=0.98\textwidth]{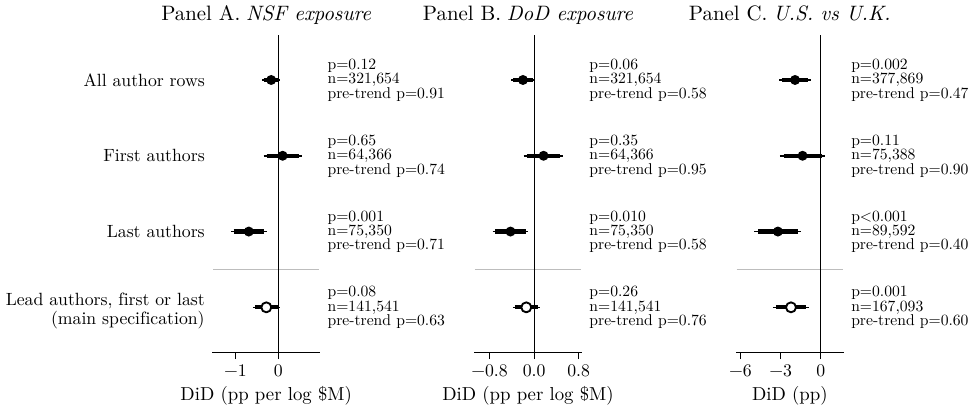}
\caption{Which author rows enter the own-base design. The within-researcher estimate with each author's pre-2025 base institution, on all author rows, first-author rows, last-author rows, and lead-author rows (first or last). Right margin: $p$-value, number of rows, and pre-trend $p$-value.}\label{fig:authorgrid}
\end{figure}

\begin{figure}[!htbp]\centering
\includegraphics[width=0.98\textwidth]{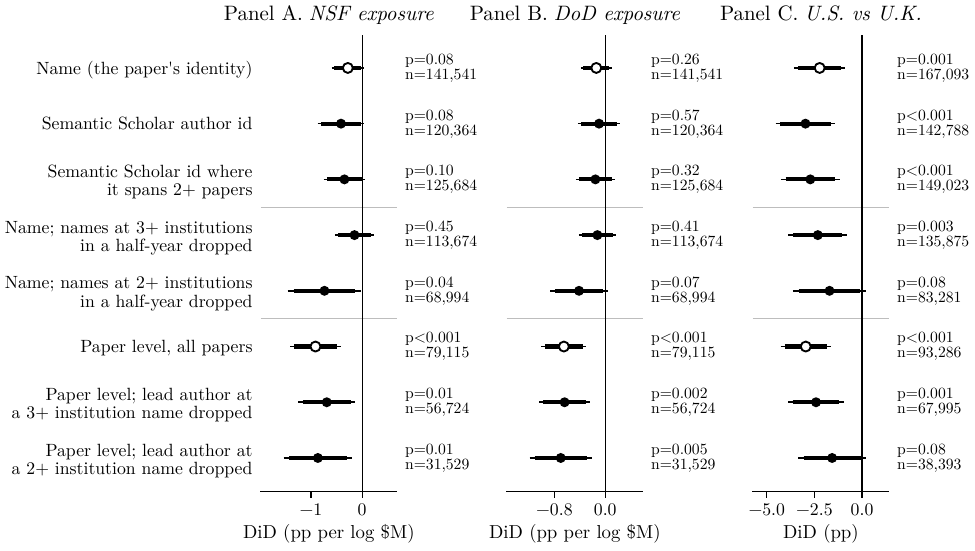}
\caption{Author identity. Own-base within-researcher estimates when authors are linked by normalized names (headline), by Semantic Scholar author identifiers (two variants), or by names after dropping names that several researchers share (two definitions); and paper-level estimates after dropping papers whose lead authors carry such names. Right margin: $p$-value and number of observations.}\label{fig:identity}
\end{figure}

\begin{figure}[!htbp]\centering
\includegraphics[width=0.98\textwidth]{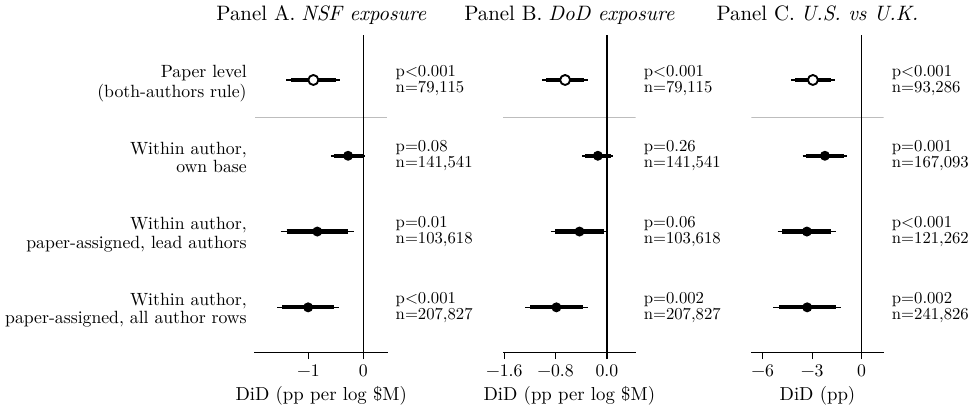}
\caption{Within-researcher estimates. First row: the paper-level estimate of Figure~\ref{fig:es}. Other rows: author-paper rows of U.S.\ (and U.K.) university authors; author fixed effects, category and year fixed effects. ``Own base'': the author's exposure is that of their last institution before 2025 (base-fixed first and last authors). ``Paper-assigned'': each paper carries the both-authors exposure of the institutions listed on it, for first and last authors and for all author rows. Funding contrasts in percentage points per log million dollars, the country contrast in percentage points; right margin: $p$-value and number of author-paper rows. Thick bars 90\% and thin bars 95\% confidence intervals. The own-base rows and the paper-assigned rows use different samples; on the paper-assigned sample, the own base gives $-0.36$ (NSF), $-0.20$ (DoD), and $-2.99$ (U.S.--U.K.).}\label{fig:authors}
\end{figure}

\begin{figure}[!htbp]\centering
\includegraphics[width=0.98\textwidth]{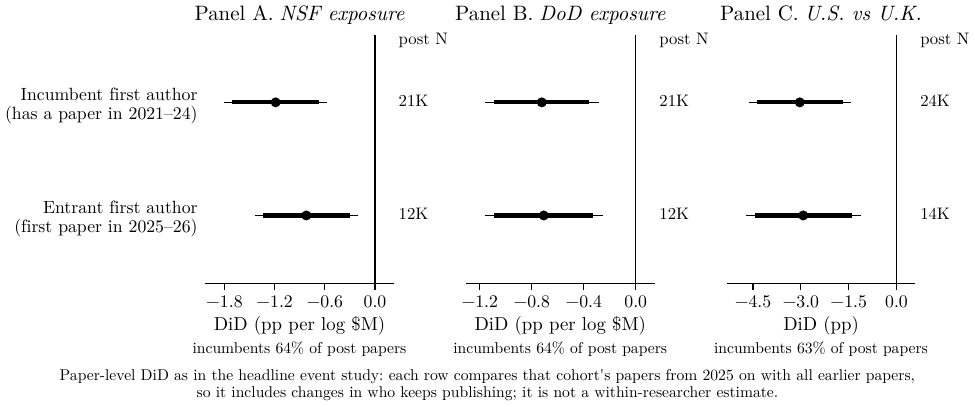}
\caption{Incumbents and entrants. Paper-level difference-in-differences as in Figure~\ref{fig:es}, with the post-period papers split by whether the first author has a paper in our corpus dated 2021--2024 (incumbents) or not (entrants); each row compares that group's papers from 2025 on with all earlier papers, so it is not a within-researcher estimate. Funding contrasts in percentage points per log million dollars, the country contrast in percentage points; thick bars 90\% and thin bars 95\% confidence intervals; right margin: number of post-period papers.}\label{fig:incumbent}
\end{figure}

\begin{figure}[!htbp]\centering
\includegraphics[width=0.98\textwidth]{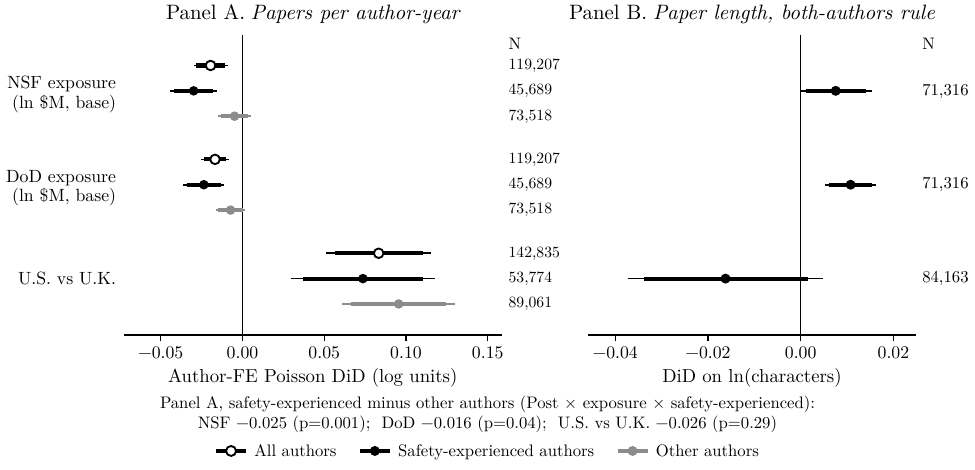}
\caption{Research output. Panel A: papers per author-year, author fixed-effects Poisson regressions on the author $\times$ year panel of U.S.\ (and U.K.) university authors, for all authors, for authors with a safety paper before 2025, and for other authors; coefficients in log units, per log million dollars for the funding contrasts; the difference between the two groups is reported in the note below the panels. Panel B: the length of papers, difference-in-differences on the log number of characters of the full text, both-authors sample. Right margins: number of observations.}\label{fig:productivity}
\end{figure}

\begin{figure}[!htbp]\centering
\includegraphics[width=0.98\textwidth]{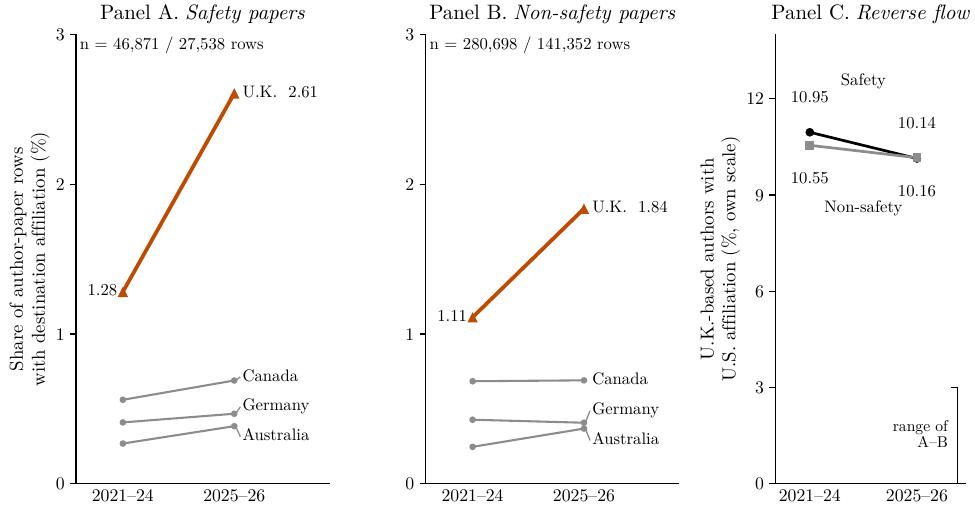}
\caption{Cross-border affiliations of U.S.-based authors. Share of author-paper rows carrying an affiliation in the destination country, among authors whose base country (last affiliation before 2025) is the United States, for safety (Panel A) and non-safety (Panel B) papers, and the reverse flow of U.K.-based authors into U.S.\ affiliations (Panel C, own scale); before $=$ 2021--2024, after $=$ January 2025 to July 2026. Author linkage is name-based.}\label{fig:mover}
\end{figure}

\begin{figure}[!htbp]\centering
\includegraphics[width=0.98\textwidth]{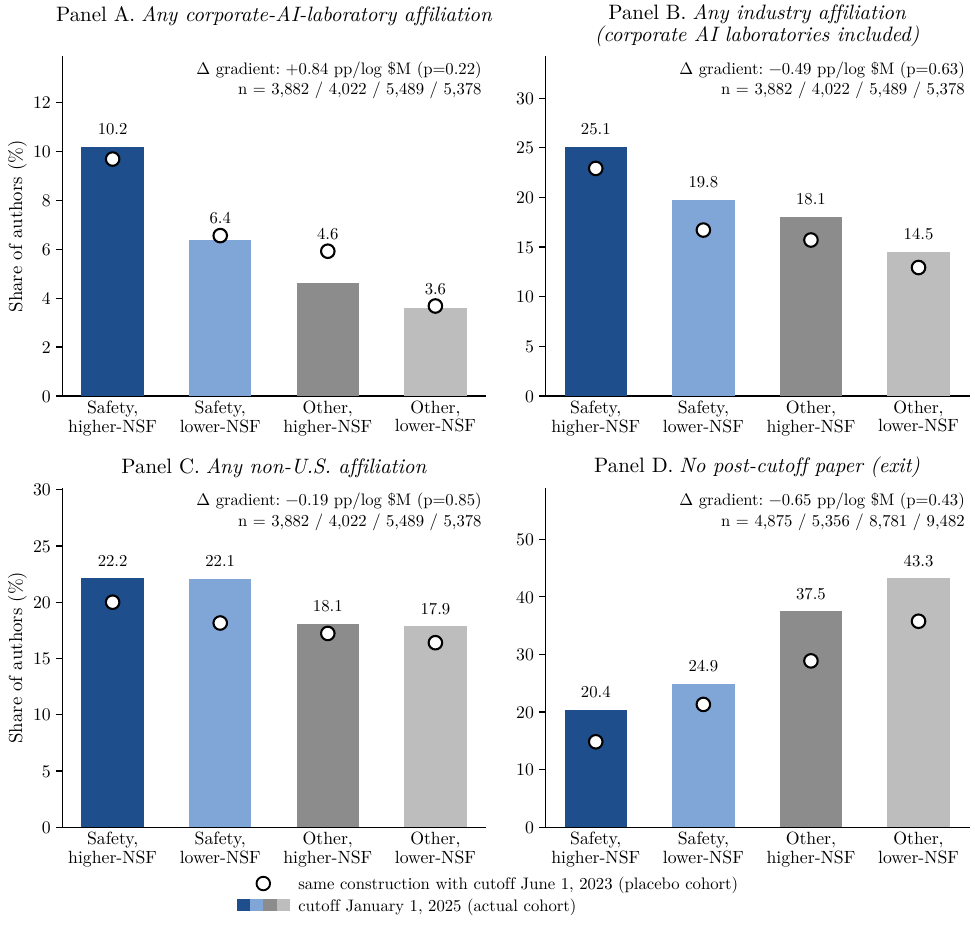}
\caption{Destinations of U.S.\ university authors. Authors based at U.S.\ universities with at least two papers before the cutoff, split by whether they wrote a safety paper before it and by NSF exposure above or below the median. Panels: share of authors whose later papers list a corporate AI laboratory (A), any firm including these laboratories (B), a non-U.S.\ institution (C), and share with no later paper (D). Bars: cutoff January 1, 2025; circles: the same construction with cutoff June 1, 2023 (placebo cohort). In each panel: the change from the placebo to the actual cohort in the NSF gradient of safety authors relative to other authors ($\Delta$ gradient), with its $p$-value and the numbers of authors.}\label{fig:sectormove}
\end{figure}

\clearpage
\section{Further Checks}\label{app:checks}

This appendix collects the further checks referred to in Sections~\ref{sec_results} and~\ref{sec_mech}.

\begin{figure}[!htbp]\centering
\includegraphics[width=0.98\textwidth]{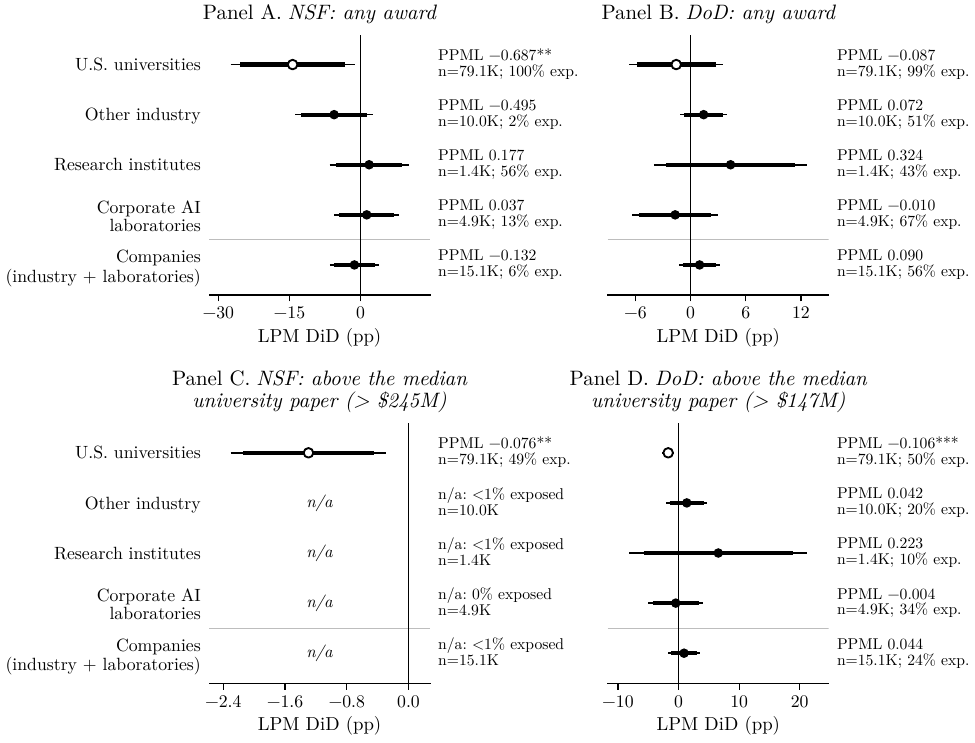}
\caption{Institution types with binary exposure: an indicator for any NSF (DoD) award, and an indicator for exposure above the median university paper, by institution type and with the exposure of Figure~\ref{fig:insttype}. Linear-probability difference-in-differences in percentage points; ``n/a'': too few exposed papers; right margin: the PPML estimate, the number of papers, and the share of exposed papers.}\label{fig:insttype_binary}
\end{figure}

\begin{figure}[!htbp]\centering
\includegraphics[width=0.98\textwidth]{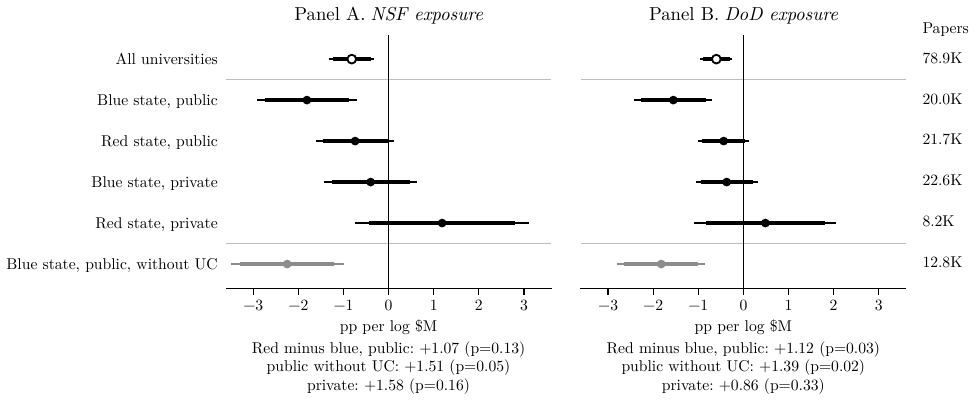}
\caption{State politics and public universities. The funding gradients of Figure~\ref{fig:es} for papers whose two lead universities are both public or both private (as recorded in HERD) and both in states that voted for the Democratic Party candidate in the 2024 presidential election (blue) or both in states that voted for the Republican candidate (red); papers whose two lead institutions have a HERD record. Hollow markers: all universities. Gray: public universities in blue states without the campuses of the University of California (UC). Below each panel: the red-minus-blue difference among public universities (with and without UC) and among private universities, from a model in which every coefficient varies with the state's vote. Linear-probability difference-in-differences; thick bars 90\% and thin bars 95\% confidence intervals; robust standard errors. Right margin: papers.}\label{fig:redblue}
\end{figure}

\begin{figure}[!htbp]\centering
\includegraphics[width=0.98\textwidth]{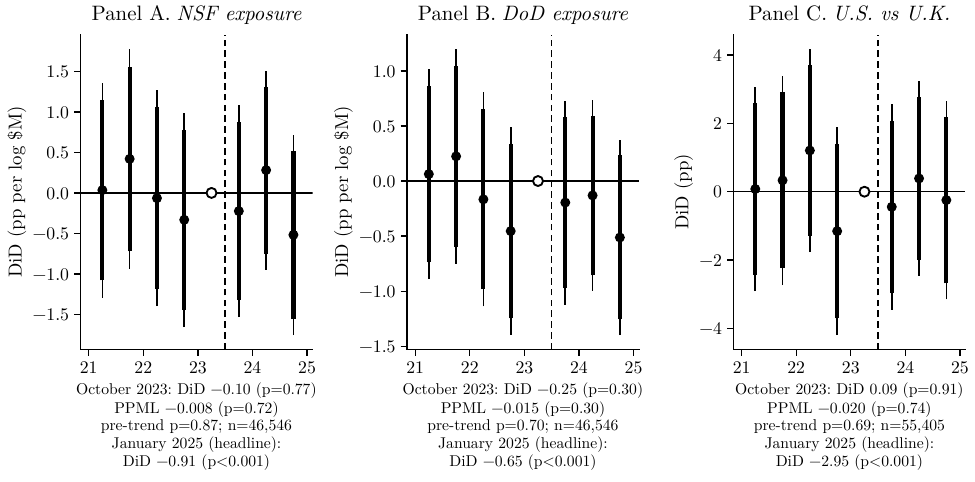}
\caption{The October 2023 executive order. Half-yearly event studies within the Biden era (papers dated 2021--2024), with the post indicator set at October 30, 2023; reference: the first half of 2023; dashed line: the start of the second half of 2023; specification otherwise as in Figure~\ref{fig:es}. Below each panel: the pooled estimate for the October 2023 episode with its $p$-value, the PPML estimate, the pre-trend $p$-value, the number of papers, and the January 2025 headline estimate for comparison.}\label{fig:bideneo}
\end{figure}

\begin{figure}[!htbp]\centering
\includegraphics[width=0.98\textwidth]{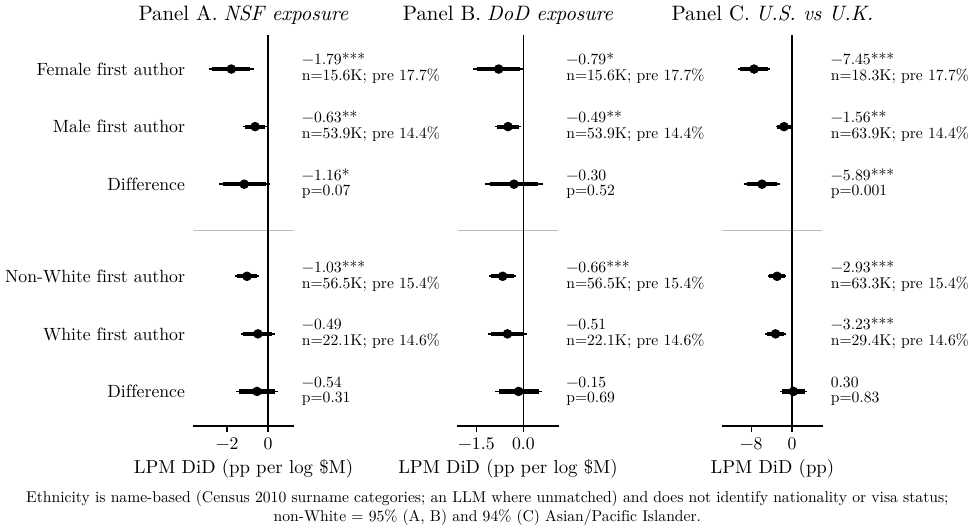}
\caption{Gender and ethnicity of the first author. Linear-probability difference-in-differences for each group and the triple interaction Post $\times$ exposure $\times$ group. Gender from the first name; ethnicity from the surname (2010 U.S.\ Census categories, a language model where unmatched), which does not identify nationality or visa status.}\label{fig:het}
\end{figure}

\begin{figure}[!htbp]\centering
\includegraphics[width=0.98\textwidth]{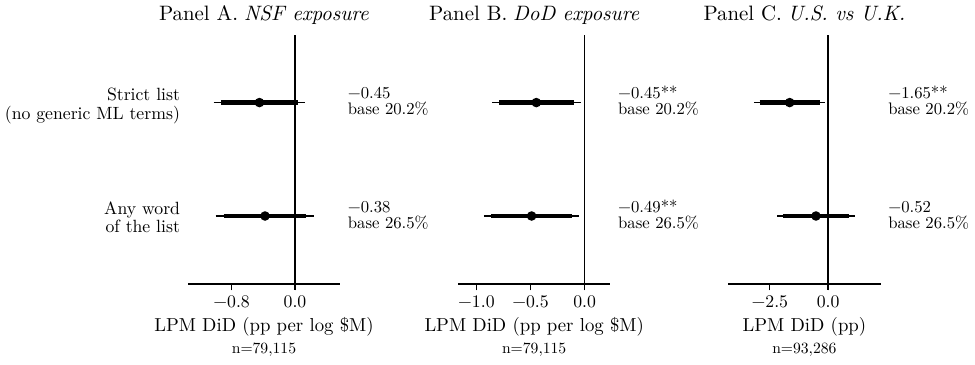}
\caption{The federal flagged-word list. Outcome: the abstract contains a word of the list of terms flagged by federal agencies in 2025 studied by \citet{widmer2026econ} (strict list and any-word list), for all papers regardless of the safety label. Linear-probability difference-in-differences in percentage points; right margin: the base rate.}\label{fig:econlist}
\end{figure}

\begin{figure}[!htbp]\centering
\includegraphics[width=0.98\textwidth]{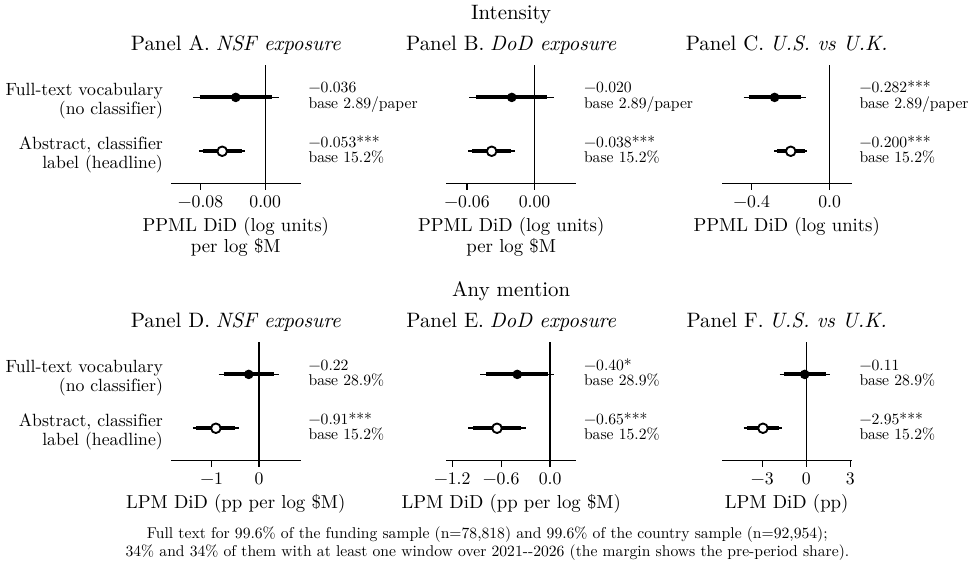}
\caption{Full-text safety vocabulary without a classifier. Outcomes: whether the full text contains any passage with an unambiguous term of the 394-term safety vocabulary (linear probability, percentage points), and the number of such passages (PPML, log units, with a control for the number of pages). Right margin: the base rate. Full texts cover 99.6\% of both samples.}\label{fig:ftraw}
\end{figure}

\begin{figure}[!htbp]\centering
\includegraphics[width=0.98\textwidth]{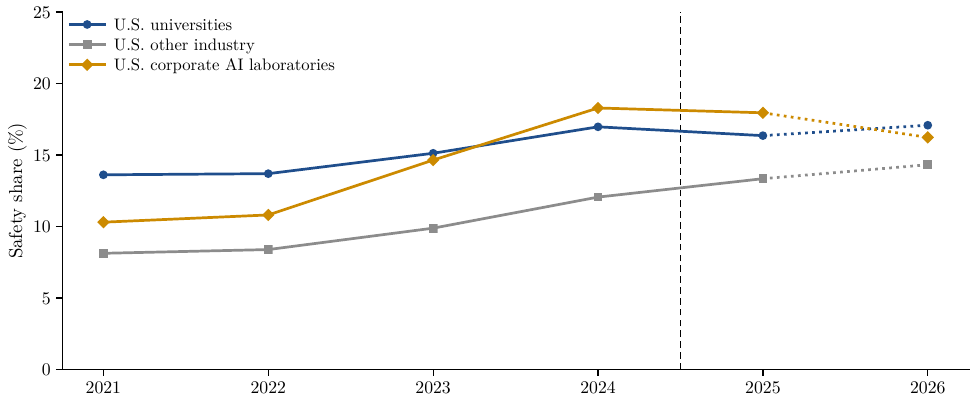}
\caption{U.S.\ safety share by sector: universities, other industry, and corporate AI laboratories (Section~\ref{sec_data}); a paper belongs to a sector when its first and last authors are at U.S.\ institutions of that type. Yearly; dotted segment: 2026, January--July. Dashed line: January 2025.}\label{fig:sector}
\end{figure}

\begin{figure}[!htbp]\centering
\includegraphics[width=0.98\textwidth]{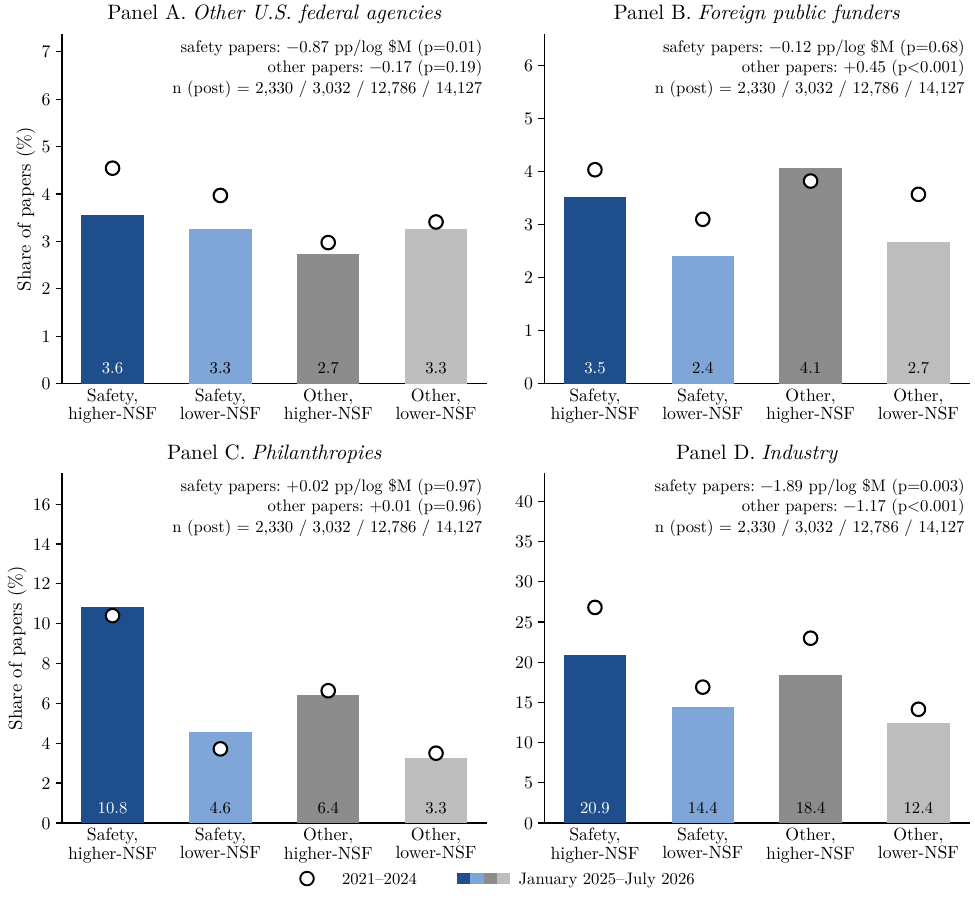}
\caption{Other funders. Share of U.S.\ university papers that name a funder of the given type (industry, philanthropy, foreign public funders, and U.S.\ federal agencies other than the five science agencies of Figure~\ref{fig:fundexcl}) close to funding vocabulary in the full text, for safety and other papers at universities above and below the median of NSF exposure, 2021--2024 and January 2025 to July 2026. In each panel: the Post $\times$ $\ln$ NSF difference-in-differences among safety papers and among other papers, in percentage points per log million dollars, with $p$-values.}\label{fig:funders}
\end{figure}

\begin{figure}[!htbp]\centering
\includegraphics[width=0.98\textwidth]{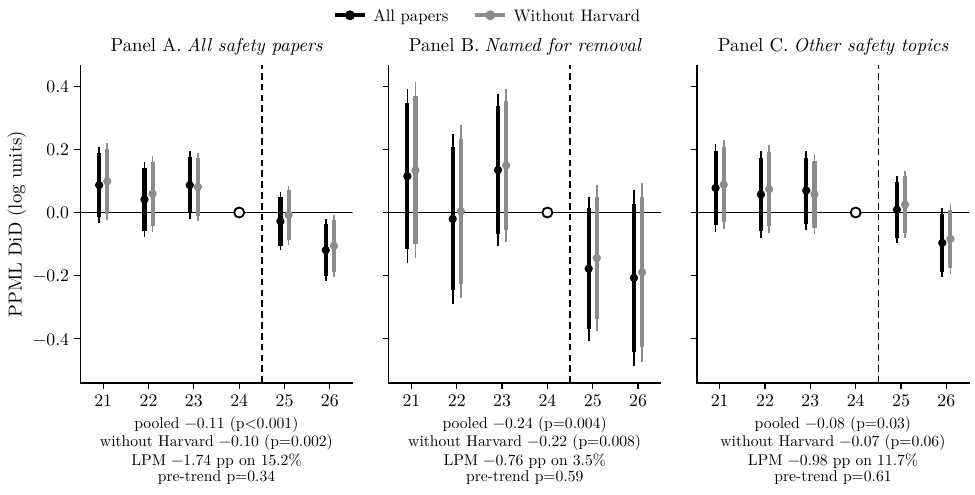}
\caption{Terminated awards: AI vocabulary alone. As Figure~\ref{fig:termawards}, for the narrower definition: papers whose two lead institutions both lost at least one terminated NSF award with AI vocabulary in its title or abstract (48\% of the papers).}\label{fig:termawards_aiml}
\end{figure}

\FloatBarrier
\begin{table}[!htbp]\centering
\caption{The dollar amount of terminated awards. U.S.\ university papers (both-authors rule) whose two lead institutions both lost at least one terminated NSF award of the kind (classification of Table~\ref{tab:terminated}). Coefficient on Post $\times$ terminated dollars; terminated dollars: $\ln(1+\$M)$ of the obligations of the institution's terminated awards of the kind, placed on institutions with the routing rules of the exposure data, the smaller of the two lead institutions' values. Linear probability, outcome in percentage points; category and year fixed effects; robust standard errors; $p$, clustered: standard errors clustered by the first author's institution. Without Harvard: papers with a lead author at any Harvard institution dropped; Harvard's terminated awards with AI vocabulary or a safety term amount to \$24.7 million, four times as much as any other university. Pre-trend $p$: joint test of the 2021--2023 interactions of the yearly event study (reference 2024).}\label{tab:horserace}
\begingroup\singlespacing
\IfFileExists{../results_v11x/tab_v11x_A20_term_amounts.tex}{{\footnotesize
\begin{tabular}{@{}lcccccc@{}}
\toprule
 & Coef. & (SE) & $p$ & $p$, clustered & Pre-trend $p$ & Papers \\
\midrule
\multicolumn{7}{@{}l}{\emph{A. Awards with AI vocabulary or a safety term}} \\
All papers & $-0.78$ & (0.57) & 0.17 & 0.45 & 0.01 & 45,098 \\
Without Harvard & $0.68$ & (0.80) & 0.39 & 0.51 & 0.08 & 43,657 \\
\addlinespace[3pt]
\multicolumn{7}{@{}l}{\emph{B. Awards with AI vocabulary only}} \\
All papers & $-1.46^{**}$ & (0.62) & 0.02 & 0.10 & 0.05 & 38,119 \\
Without Harvard & $-0.36$ & (0.93) & 0.69 & 0.76 & 0.07 & 36,757 \\
\bottomrule
\end{tabular}}
}{}
\endgroup
\end{table}

\begin{table}[!htbp]\centering
\caption{What the NSF terminated. The 1,667 awards on NSF's list of terminated awards (export of June 5, 2025), by the vocabulary of their titles and abstracts: AI and machine-learning terms (artificial intelligence, machine learning, deep learning, neural network, language model, foundation model, and related terms); the 113 unambiguous terms of the 394-term safety vocabulary of Section~\ref{sec_aux}; and the stems interpretab* and explainab*. AI-related awards (Section~\ref{sec_mech2}): the awards with AI/ML vocabulary or an unambiguous safety term. Placed: the award's recipient is an institution of the exposure data (Section~\ref{sec_data}). Obligated dollars as listed by the NSF.}\label{tab:terminated}
\begingroup\singlespacing
\IfFileExists{../results_v11x/tab_v11x_A21_terminated_or.tex}{{\footnotesize
\begin{tabular}{@{}lrrrr@{}}
\toprule
 & \multicolumn{2}{c}{All directorates} & \multicolumn{2}{c}{Computer science (CSE)} \\
\cmidrule(lr){2-3}\cmidrule(l){4-5}
Awards & Number & \$M & Number & \$M \\
\midrule
all terminated awards & 1,667 & 1,345.1 & 118 & 61.7 \\
placed on an institution of the exposure data & 1,485 & 1,151.3 & 117 & 61.5 \\
AI/ML vocabulary in title or abstract & 162 & 88.1 & 40 & 17.4 \\
at least one unambiguous safety term & 48 & 34.2 & 22 & 11.7 \\
AI/ML vocabulary and an unambiguous safety term & 10 & 4.2 & 9 & 4.0 \\
AI/ML vocabulary or an unambiguous safety term & 200 & 118.1 & 53 & 25.2 \\
interpretab* or explainab* in title or abstract & 15 & 7.4 & 10 & 4.1 \\
AI/ML vocabulary and interpretab* or explainab* & 14 & 6.7 & 10 & 4.1 \\
\bottomrule
\end{tabular}}
}{}
\endgroup
\end{table}

\end{document}